\documentclass[runningheads]{llncs}
\usepackage[T1]{fontenc}
\usepackage{graphicx}
\usepackage{subcaption}
\usepackage[T1]{fontenc}
\usepackage[utf8]{inputenc}
\usepackage{amsmath,amssymb}
\usepackage{booktabs}
\usepackage{algorithm}
\usepackage{algpseudocode}
\usepackage{xcolor}
\usepackage[hidelinks]{hyperref}
\usepackage{url}
\usepackage{tabularx}
\newcolumntype{C}{>{\centering\arraybackslash}X}

\newcommand{\Ntraces}{9M}          
\newcommand{\Nprof}{1M}           
\newcommand{\Natt}{3M}            

\newcommand{\Scope}{LeCroy WaveRunner 8104}
\newcommand{\Tacquisition}{234}

\newcommand{\Zq}{\mathbb{Z}_q}
\newcommand{\mlkem}{ML-KEM}
\newcommand{\mldsa}{ML-DSA}

\definecolor{unverifiedcol}{RGB}{204,85,0}

\newcommand{\zenodolink}{https://doi.org/10.5281/zenodo.25195575}

\begin{document}
\title{An Absorbing Problem: Second-Order Key Recovery from the Masked Keccak Absorption of a Unified ML-KEM/ML-DSA FPGA Implementation}
\titlerunning{Second-Order Key Recovery from Masked Keccak Absorption}

\author{Peio Urrutibeaskoa\inst{1}\orcidID{0009-0005-4185-4752} \and
Diego Munuera\inst{1}\orcidID{0000-0002-7735-6203} \and
Patrik Dobias\inst{2}\orcidID{0000-0002-7321-7003} \and
Lukas Malina\inst{2}\orcidID{0000-0002-7208-2514} \and
Unai Rioja\inst{1}\orcidID{0000-0003-0892-3611}}
\authorrunning{P. Urrutibeaskoa et al.}
\institute{Ikerlan Technological Research Centre, Arrasate-Mondrag\'{o}n, Gipuzkoa, Spain \and
Brno University of Technology, Czech Republic}

\maketitle              
\begin{abstract}
The transition to post-quantum cryptography has moved from standardization to deployment, and hardware accelerators for the NIST standards FIPS~203 (\mlkem) and FIPS~204 (\mldsa) are now becoming available. To resist side-channel analysis, these designs usually adopt the masking countermeasure, which splits every sensitive value into shares so that no single share depends on the secret. In hardware, however, a first-order masked implementation may update both shares of a value in the same clock cycle. When it does, a second-order dependency can collapse into a single univariate sample, so a design that is secure at first order may still admit a far cheaper attack than its masking order suggests.

We study this effect on a recently proposed unified first-order masked \mldsa/\mlkem{} FPGA architecture. We find no exploitable first-order leakage, but identify a second-order leakage in the masked Keccak absorption during the Fujisaki--Okamoto re-encryption of \mlkem{} decapsulation, where this same-cycle share update exposes the Hamming weight of the unmasked message in the variance of the leakage. Using chosen ciphertexts that reduce each message bit to a single secret coefficient, a univariate second-order CPA recovers the full \mlkem{}-768 secret key from \Ntraces~traces and key enumeration.

We further propose a low-cost countermeasure that randomises the pre-absorption state without modifying the masking scheme and we validate it experimentally and observe no exploitable second-order leakage. Our findings indicate that, for masked post-quantum hardware, first-order masking is necessary but not sufficient, and motivate second-order evaluation in order to know the actual security level of an implementation.

\keywords{Post-quantum cryptography \and \mlkem{} \and Side-channel analysis \and Masking \and Second-order analysis \and Chosen-ciphertext attack \and FPGA \and Keccak.}
\end{abstract}

\section{Introduction}
\label{sec:intro}

With the publication of FIPS~203 and FIPS~204 in 2024, the migration to post-quantum cryptography (PQC) has entered its deployment phase. Module-lattice-based schemes such as ML-KEM and ML-DSA are already being integrated into physically accessible targets: secure elements, hardware roots of trust and industrial embedded devices. Consequently, resistance against side-channel attacks (SCA) is not an optional property of a PQC implementation any more, but a certification requirement: schemes like Common Criteria~\cite{cc} evaluate a device under test by applying a battery of known attacks, and PQC implementations are no exception.

The standard algorithmic countermeasure against SCA is masking~\cite{chari1999}. Masking lattice-based schemes can be, however, substantially more complex than masking a block cipher. \mlkem{} mixes arithmetic operations in $\Zq$ (polynomial arithmetic, NTT, compression) with Boolean operations (hashing, message encoding and decoding, ciphertext comparison), so a masked implementation must repeatedly switch between arithmetic and Boolean sharings~\cite{goubin2001,coron2014}, one of the main difficulties of masking
such schemes.

A second difficulty is intrinsic to the Fujisaki--Okamoto (FO) transform that gives the KEM its IND-CCA2 security: during decapsulation the decrypted message is re-hashed and re-encrypted, so the message, a direct function of the long-term secret key, is manipulated by the masked hash and the surrounding datapath on every execution. In hardware this is further
aggravated by parallelism: a single clock cycle that updates both shares of a
sensitive word can recombine them and expose the word in a higher statistical
moment~\cite{mangard2005}.

Most of the published side-channel analyses of PQC implementations target software, typically on ARM Cortex-M4~\cite{xu2021,ravi2020,ngo2021,wang_wccl22,backlund2023,dubrova2023}. Attacks on FPGA and ASIC implementations exist but are considerably fewer, and attacks on \emph{masked} PQC hardware rarer still: to our knowledge the only reported key-recovery attack targets a design whose two message shares are recombined into a single register, so that the exploited leakage is first order~\cite{ji2023}.

Moreover, such designs are typically validated by leakage assessment (most often TVLA~\cite{tvla}) rather than by demonstrated key recovery, and are then reused as building blocks. Yet leakage detection and attack resistance are different properties: prior work has shown the limitations of conformance-style schemes such as ISO/IEC~17825~\cite{iso17825}, and that assessing SCA security on the basis of TVLA alone is generally not sufficient, since both false positives and false negatives occur~\cite{whitnall2019,rioja2022}. A statistical test only reveals the particular form of leakage it is designed to detect, so the absence of a detection does not imply the absence of an exploitable attack. Conversely, detected leakage is not necessarily exploitable.

In this paper we evaluate the side-channel resistance of the
unified masked \mldsa/\mlkem{} hardware architecture recently proposed
by Dobias et al.~\cite{twobirds}, which extends the unprotected DiKy
design~\cite{diky} with first-order masking. We focus on the \mlkem{} decapsulation path and, specifically, on the masked Keccak absorption of the decrypted message during the FO re-encryption
$G(m\,\|\,H(pk))$. We show that when the two Boolean shares of a message lane are exclusive-ored into the Keccak state register in the \emph{same} clock cycle ($ \texttt{reg\_s}\leftarrow\texttt{reg\_s}\oplus\texttt{msg}$), the register transition carries the Hamming distance between the shares, which for a two-share Boolean encoding is the Hamming weight of the unmasked message word. The dependency is thus of second order, but univariate, and we turn this observation into a key-recovery attack. All results are obtained on our own power-trace acquisitions on a ChipWhisperer CW305 board as the fixed/random datasets published with the target~\cite{twobirds} are a TVLA artefact and cannot mount a chosen-ciphertext attack.

Our contributions can be summarised as follows:

\begin{enumerate}
  \item We evaluate the first-order security of the unified masked
      architecture of~\cite{twobirds} and find no exploitable
      first-order leakage, in line with the evaluation reported for it.
      Extending the analysis to the second order, we identify a leakage
      in the masked Keccak absorption during \mlkem{} decapsulation and
      establish its root cause at the RTL level: both shares of the
      message enter the state register in a single cycle, turning a
      first-order-secure value into a univariate second-order leak.

  \item We mount a chosen-ciphertext construction that makes each
      recovered message bit depend on a single secret coefficient and exploit the leakage with a univariate second-order CPA that
      recovers the full \mlkem{}-768 secret key from \Ntraces~traces (\Natt~traces per secret polynomial) with a light key-enumeration step.
  
    \item We publicly release the power-trace dataset acquired for this work, on which all the analyses and attacks in this paper are based, enabling their independent reproduction\footnote{Data available at \url{\zenodolink}}.
        
    \item We propose, implement and evaluate a countermeasure that randomly pre-charges one Keccak lane before absorption, removing the second-order leak, and we show that the attack no longer succeeds against the protected implementation. We also publicly release the countermeasure\footnotemark[1].

\end{enumerate}

The remainder of this paper is organised as follows. Section~\ref{sec:background}
recalls \mlkem{} decapsulation, masking, side-channel
analysis and leakage assessment. Section~\ref{sec:related} reviews prior
side-channel analyses of PQC software and hardware. Section~\ref{sec:target} describes
the target architecture, the masked Keccak, and the measurement setup.
Section~\ref{sec:leakage} characterises the leakage and establishes its root cause.
Section~\ref{sec:attack} presents the attack and its experimental evaluation.
Section~\ref{sec:discussion} discusses detection versus exploitation, countermeasures
and limitations, and Section~\ref{sec:conclusion} concludes.

\section{Background}
\label{sec:background}

\subsection{Notation}

Let $q = 3329$ and $n = 256$. We work over the polynomial ring
$R_q = \mathbb{Z}_q[X]/(X^{n}+1)$, whose elements are polynomials of degree
less than $n$ with coefficients in $\mathbb{Z}_q$. Ring elements are written in
lowercase (e.g.\ $v \in R_q$), vectors of ring elements in bold lowercase
(e.g.\ $\mathbf{u} \in R_q^{k}$) and matrices in bold uppercase
(e.g.\ $\mathbf{A} \in R_q^{k\times k}$), where $k$ denotes the module rank.
For a polynomial $v$ we denote its $i$-th coefficient by $v_i$, and we use
$x \leftarrow \chi$ to indicate that $x$ is sampled according to a distribution
$\chi$; in particular, $\mathrm{CBD}_{\eta}$ is the centered binomial
distribution of parameter $\eta$, whose support is $\{-\eta,\dots,\eta\}$, and $\mathcal{U}$ is the uniform distribution.

Rounding to the nearest integer is written $\lceil\cdot\rfloor$ (ties up). Following the FIPS~203 specification~\cite{FIPS203}, the
compression and decompression maps are
\begin{align}
  \mathrm{Compress}_d(x)   &= \Big\lceil (2^{d}/q)\cdot x \Big\rfloor \bmod 2^{d}, \\
  \mathrm{Decompress}_d(x) &= \Big\lceil (q/2^{d})\cdot x \Big\rfloor ,
\end{align}
applied coefficient-wise to ring elements. $\mathrm{Compress}_1$ maps a coefficient $w \in \mathbb{Z}_q$ to the message bit
$1$ only if $q/4 < w < 3q/4$.

The SHA3 hash function family is instantiated as $H=\mathrm{SHA3\text{-}256}$, $G=\mathrm{SHA3\text{-}512}$ and $J=\mathrm{SHAKE256}$.

For side-channel analysis, $\mathrm{HW}(\cdot)$ denotes the Hamming weight of a
bit-vector and $\mathrm{HD}(a,b) = \mathrm{HW}(a \oplus b)$ the Hamming distance
between two register states.

\subsection{ML-KEM and the Decapsulation Procedure}

\label{subsec:mlkem}
\mlkem~\cite{FIPS203}, standardised from CRYSTALS-Kyber, is a key-encapsulation
mechanism whose IND-CCA2 security is obtained by applying a Fujisaki--Okamoto (FO)
transform~\cite{fo1999,hhk2017} to an IND-CPA public-key encryption scheme (K-PKE). ML-KEM is equipped with three parameter sets, each targeting a different security category. All parameter sets share the ring dimension $n=256$ and modulus
$q=3329$; the security level is set by the module rank $k$ and the noise and
compression parameters, as summarised in Table~\ref{tab:mlkem-params}.

\begin{table}[h]
\centering
\caption{\mlkem{} parameter sets.}
\label{tab:mlkem-params}
\begin{tabularx}{\textwidth}{l *{7}{C} c}
\toprule
Parameter set & $n$ & $q$ & $k$ & $\eta_1$ & $\eta_2$ & $d_u$ & $d_v$ & Security category\\
\midrule
ML-KEM-512  & 256 & 3329 & 2 & 3 & 2 & 10 & 4 & 1 \\
ML-KEM-768  & 256 & 3329 & 3 & 2 & 2 & 10 & 4 & 3 \\
ML-KEM-1024 & 256 & 3329 & 4 & 2 & 2 & 11 & 5 & 5 \\
\bottomrule
\end{tabularx}
\end{table}

We recall only the parts exercised during decapsulation. 
The long-term secret is a short vector $\mathbf{s}\leftarrow\mathrm{CBD}_{\eta_1}^{k}$. Encryption of a message $m$ into a ciphertext $c=(\mathbf{u},v)$ is given in Algorithm~\ref{alg:encrypt}. Decryption of a message $m$ from a ciphertext $c=(\mathbf{u},v)$ is given in Algorithm~\ref{alg:decrypt}. Finally, decapsulation, which composes decryption with an FO re-encryption check, is given in algorithm~\ref{alg:decaps}.

\begin{algorithm}[h]
\caption{\textsc{K-PKE.Encrypt}}\label{alg:encrypt}
\begin{algorithmic}[1]
\Require public key $pk=(\hat{\mathbf{t}},\rho)$, message $m$, randomness $r$
\Ensure ciphertext $c=(\mathbf{u},v)$
  \State $\hat{\mathbf{A}}\gets\mathrm{ExpandA}(\rho)$
  \State $(\mathbf{y},\mathbf{e}_1,e_2)\gets\mathrm{SampleNoise}(r)$
         \Comment{$\mathbf{y},\mathbf{e}_1\!\leftarrow\!\mathrm{CBD}_{\eta_1},\;e_2\!\leftarrow\!\mathrm{CBD}_{\eta_2}$}
  \State $\mathbf{u}\gets\mathrm{NTT}^{-1}\!\big(\hat{\mathbf{A}}^{\mathsf T}\circ\mathrm{NTT}(\mathbf{y})\big)+\mathbf{e}_1$
  \State $v\gets\mathrm{NTT}^{-1}\!\big(\hat{\mathbf{t}}^{\mathsf T}\circ\mathrm{NTT}(\mathbf{y})\big)+e_2+\mathrm{Decompress}_1(m)$
  \State \textbf{return} $c=\big(\mathrm{Compress}_{d_u}(\mathbf{u}),\,\mathrm{Compress}_{d_v}(v)\big)$
\end{algorithmic}
\end{algorithm}

\begin{algorithm}[h]
\caption{\textsc{K-PKE.Decrypt}}\label{alg:decrypt}
\begin{algorithmic}[1]
\Require secret key $\mathbf{s}$, ciphertext $c=(\mathbf{u},v)$
\Ensure message $m\in\{0,1\}^{n}$
  \State $\mathbf{u}'\gets\mathrm{Decompress}_{d_u}(\mathbf{u})$
  \State $v'\gets\mathrm{Decompress}_{d_v}(v)$
  \State $w \gets v'-\mathrm{NTT}^{-1}\!\big(\hat{\mathbf{s}}^{\mathsf T}\circ\mathrm{NTT}(\mathbf{u}')\big)$
  \State $m \gets \mathrm{Compress}_1(w)$
  \State \textbf{return} $m$
\end{algorithmic}
\end{algorithm}

\begin{algorithm}[h]
\caption{\textsc{ML-KEM.Decaps}}\label{alg:decaps}
\begin{algorithmic}[1]
\Require decapsulation key $dk=(\mathbf{s},pk,h,z)$, ciphertext $c$
\Ensure shared key $K$
  \State $m' \gets \textsc{K-PKE.Decrypt}(dk,c)$
        
  \State $(K',~r') \gets G(m'\,\|\,h)$
  \State $\bar K \gets J(z\,\|\,c)$
  \State $c' \gets \textsc{K-PKE.Encrypt}(pk,m';r')$
  \If {$c\neq c'$}
    \State $K' \gets \bar K$
  \EndIf
  \State \textbf{return} $K'$
\end{algorithmic}
\end{algorithm}

In decryption, the polynomial $w=v-\mathbf{s}^{\mathsf T}\mathbf{u}$, recovered in
line~2 of Algorithm~\ref{alg:decrypt}, depends only on the secret key $\mathbf{s}$ and public ciphertext values $v$ and $\mathbf{u}$. Then, the message bits are derived from the coefficients of $w$ using the function $\mathrm{Compress}_1$.

Decapsulation (Algorithm~\ref{alg:decaps}) then re-derives the encryption coins
from the decrypted message and re-encrypts it, returning the shared key only if
the recomputed ciphertext matches. Throughout this paper we target
ML-KEM-768.

\subsection{Masking of Lattice-Based Schemes}

Masking is the standard algorithmic countermeasure against power and
electromagnetic side-channel analysis~\cite{chari1999,isw2003}. A sensitive
variable is split into $d+1$ shares such that any $d$ of them are jointly
independent of the secret; the parameter $d$ is the masking \emph{order}, and an
attacker must recombine all $d+1$ shares---i.e.\ mount a $(d{+}1)$-th order
attack---to recover the secret. Two sharings are used in practice. In
\emph{Boolean} masking a variable is split with exclusive-or,
$x = x_0 \oplus \dots \oplus x_d$, which suits bitwise operations such as
sampling, hashing, message (de)coding and comparison. In \emph{arithmetic}
masking it is split with modular addition,
$x = (x_0 + \dots + x_d) \bmod q$, which suits the polynomial arithmetic of
lattice schemes (additions, multiplications and the NTT). Linear operations are
applied to each share independently, whereas non-linear operations require
dedicated gadgets that combine the shares without exposing the secret.

The implementation analysed in this work applies
\emph{first-order} masking ($d=1$) throughout the \mlkem{} decapsulation path and
realises both conversion directions in a single unified gadget following the
low-latency construction of Fritzmann et al.~\cite{fritzmann2021}; we describe
this gadget and its integration in Section~\ref{sec:target}.

\subsection{Side-Channel Analysis}
\label{subsec:sca}

Physical implementations leak information about the data they process through
their instantaneous power consumption and electromagnetic
emanations~\cite{kja1999}. Differential and correlation power analysis (DPA/CPA)
exploit this by predicting a key-dependent intermediate value under each key
hypothesis, and retaining the hypothesis whose predictions best match the measurements.
The predictions are mapped with a leakage model, most commonly the
Hamming weight $\mathrm{HW}(\cdot)$ of a value or the Hamming distance
$\mathrm{HD}(\cdot,\cdot)$ of a register transition~\cite{brier2004}.
In CPA the match is quantified by the Pearson correlation $\rho$ between the modeled leakage and each time sample across $N$ traces.

In a correctly masked implementation no single sample depends on the secret,
so first-order CPA fails by construction: an implementation masked at order $d$
can only be broken by a \emph{$(d{+}1)$-th order} attack, which must jointly
exploit the leakage of all $d+1$ shares~\cite{schrammpaar2006,prb2009}. To do so,
the leakage of the samples at which the individual shares are manipulated is first
combined into a single value, to which a standard distinguisher is then applied.

When the shares are processed in parallel and leak at the same time sample the combination is univariate; when they leak at distinct samples it is multivariate.
The centred (mean-free) product of the relevant samples is the most widely used
combination function, but it is not the only one. Alternatives such as the
absolute difference or the normalised product have been proposed, and the optimal choice depends on the leakage model and the noise conditions~\cite{prb2009}.

Side-channel attacks are commonly classified as non-profiled or profiled.
\emph{Non-profiled} attacks, such as the DPA and CPA above, operate directly on
traces from the target device under an assumed leakage model. \emph{Profiled}
attacks instead assume the attacker controls a clone (profiling) device, on
which inputs and intermediate values, and often the internal shares
themselves, are known. This device is used to characterise the leakage in
advance, after which the target key is recovered from comparatively few traces.
The classic profiled attack is the template attack~\cite{crr2002}, which models
the leakage of each class as a multivariate Gaussian. More recently, profiled
attacks based on deep learning have become a standard tool. Rather than relying on
an explicit leakage model, point-of-interest selection and a combination function,
a neural network is trained on labeled traces from the profiling device and learns the
leakage directly from the data. Most common neural network architectures are multilayer perceptrons (MLP) and convolutional neural networks (CNN). This is particularly relevant to masked and
higher-order implementations, as the network can implicitly recombine the shares
without the analyst specifying a combination function, and convolutional
architectures are additionally robust to trace misalignment and
jitter~\cite{cagli2017}. Deep-learning attacks have been demonstrated against
masked implementations of both symmetric primitives and post-quantum
schemes~\cite{maghrebi2016,ngo2021}.

\subsection{Leakage Assessment and its Limitations}
\label{subsec:tvla}

Evaluating a masked implementation directly, by mounting every conceivable attack,
is infeasible, so designers instead rely on \emph{leakage assessment}: statistical
tests that detect the presence of data-dependent leakage without reference to a
specific attack. The dominant methodology is Test Vector Leakage Assessment
(TVLA)~\cite{tvla}. In its most common form, a Welch $t$-test compares two trace
populations, one acquired with a fixed input and one with random inputs, at every
time sample; a statistic exceeding a threshold (conventionally $|t|>4.5$) is taken
as evidence of leakage at that sample. Because the first-order test inspects only
the means of the two populations, it is blind to leakage that resides in higher
statistical moments; it was therefore extended to \emph{higher-order} and
\emph{multivariate} $t$-tests, in which the traces are mean-centred and, for order
$d$, raised to the $d$-th power or combined across samples before the test is
applied~\cite{schneidermoradi2015}. Leakage assessment of this kind underpins
conformance-style evaluation, most notably the physical-security testing
prescribed by ISO/IEC~17825~\cite{iso17825}.

Leakage assessment is, however, a \emph{detection} tool and not an
\emph{exploitation} one, and the two must not be conflated~\cite{standaert2018}. A
sub-threshold statistic attests only that the particular experiment, at the tested
order, with the available number of traces, did not surface leakage; it neither
bounds the information an adversary could extract nor certifies resistance to key
recovery. In particular, an implementation reported free of first-order leakage may
still be vulnerable to a higher-order attack whose leakage lives in a moment the
first-order test does not probe. Conversely, detected leakage is not necessarily
exploitable, and the number of traces required to \emph{detect} leakage can differ
substantially from the number required to \emph{exploit} it, so assessment trace
counts are not a reliable proxy for attack complexity~\cite{standaert2018}. These
limitations, and the risk of both false positives and false negatives, have led to
documented criticism of relying on $t$-test-based conformance schemes such as
ISO/IEC~17825 as a security guarantee~\cite{whitnall2019,rioja2022}.

\section{Related Work}
\label{sec:related}

\subsection{Side-Channel Attacks on PQC Software Implementations}

Since the Fujisaki--Okamoto transform re-encrypts the decrypted message during
decapsulation, that message is a function of the long-term secret key, and
side-channel recovery of the message under chosen ciphertexts yields the key. The
message is manipulated during decoding and re-encoding. Xu et al.~\cite{xu2021}
recovered the message coefficients of an unprotected Kyber implementation from a
single trace of the decoding step by simple electromagnetic analysis, exploiting
the differing Hamming weight of the value used to decode each bit; the same work
recovers the key from the inverse NTT with as few as two traces per secret
polynomial using crafted ciphertexts. Subsequent message-recovery attacks use
multiple traces and deep-learning classifiers, and apply to protected
implementations as well. Against unprotected software, Wang et
al.~\cite{wang_wnd23} trained multilayer perceptrons to classify message bytes.
Against masked software, Wang et al.~\cite{wang_wccl22} classified message bytes
from the sub-traces corresponding to the individual shares. Backlund et
al.~\cite{backlund2023} extended a two-network approach recovering the shuffling
indices and then the message bits to a masked and shuffled implementation,
building on the deep-learning message-recovery attacks of Ngo et al.~\cite{ngo2021}.
Dubrova et al.~\cite{dubrova2023} introduced recursive learning, initialising a
network for a given masking order from one trained at the order below, and
recovered the message bit by bit from a fifth-order masked Kyber.

A second family exploits the Fujisaki--Okamoto transform without a designated
leakage point, using side-channel leakage of the re-encryption or the ciphertext
comparison to build an oracle that is queried with chosen ciphertexts. A
plaintext-checking oracle distinguishes which of two possible messages was
decrypted: Ravi et al.~\cite{ravi2020} instantiated one from electromagnetic
leakage with a reduced-template classifier, recovering one bit of secret-key
information per trace, and Rajendran et al.~\cite{rajendran2023} and Tanaka et
al.~\cite{tanaka2023} lowered the trace count by crafting ciphertexts that expose
several message bits per query. A decryption-failure oracle, distinguishing whether
two similar ciphertexts decrypt to the same message, was realised through the timing
of the ciphertext comparison by Guo et al.~\cite{guo2020} and through its power
consumption on masked comparators by Bhasin et al.~\cite{bhasin2021}.

A separate line recovers the key from the polynomial arithmetic rather than the
message: Primas et al.~\cite{primas2017} gave the first single-trace attack on a
masked lattice implementation, reconstructing the secret from the number-theoretic
transform by soft-analytical belief-propagation analysis, later improved by Pessl
and Primas~\cite{pessl2019}.

\subsection{Side-Channel Attacks on PQC Hardware Implementations}

Side-channel analysis of hardware \mlkem{} implementations is less developed than of
software, and the leakage differs: it is dominated by the simultaneous switching of
parallel registers and is analysed with the Hamming-distance model rather than the
serial Hamming-weight model of software. The reported attacks target unprotected
designs. Carrera Rodríguez et al.~\cite{rodriguez2022} applied correlation
electromagnetic analysis to the polynomial multiplication of an unprotected FPGA
Kyber core, recovering the secret with $166{,}620$ traces under a Hamming-distance
model that requires the register reference values to be known, while Zhao et
al.~\cite{zhao2023} used correlation power analysis on the Barrett reduction with
crafted ciphertexts. Message recovery by deep learning was carried to hardware by Ji
et al.~\cite{jwn2023}, who classified the decrypted message with a multilayer
perceptron and handled the parallel byte processing of the hardware encoder through a
sliced multi-bit error-injection technique. Wang et al.~\cite{blink} recovered the
message from a parallel hardware message encoder and combined it with chosen
ciphertexts and lattice reduction for long-term key recovery; the demonstrated target
is unmasked, and applicability to masked implementations is argued but not
experimentally shown.

The only reported attack on a masked hardware ML-KEM is that of Ji and
Dubrova~\cite{ji2023}, on a first-order masked FPGA implementation of Kyber-512. In
the implementation they target, the two message shares are recombined into a single
register at the output of the masked decoder; the exploited leakage is therefore
first order, and a profiled deep-learning model under a Hamming-distance assumption
recovers the message from that register, reaching $99\%$ shared-key recovery by
repeating the decapsulation. A higher-order side-channel attack against a masked
ML-KEM hardware implementation that maintains its shares, and for which no
first-order leakage is reported, has not previously been demonstrated.

\subsection{Side-Channel Attacks on Keccak}
Side-channel analysis of Keccak in software began with studies of the SHA-3
candidates and finalists: Beno\^it and Peyrin~\cite{benoit2010} analysed the leakage
of six second-round candidates including Keccak, and Zohner et al.~\cite{zohner2012}
demonstrated attacks on the keyed (MAC) mode of the finalists on reference
implementations. For keyed Keccak specifically, Taha and Schaumont~\cite{taha2013}
introduced a systematic differential power analysis of MAC-Keccak that recovers the
absorbed secret key from a software implementation on a $32$-bit processor. A second,
more recent strand recovers the \emph{input} of the permutation from a single trace:
Kannwischer, Pessl and Primas~\cite{kpp2020} gave the first single-trace attack on
Keccak, combining template leakage with belief propagation (a soft-analytical
side-channel attack, SASCA) to reconstruct the absorbed value, and You and
Kuhn~\cite{youkuhn2020,youkuhn2021} built profiled template attacks that reconstruct
the complete SHA-3 input from one power trace on $8$-bit and $32$-bit devices;
Maillard et al.~\cite{maillard2024} extended SASCA to SHA-3 and studied its
implications for post-quantum schemes that call the hash on secret-derived inputs.
These attacks target unprotected implementations. Protected software Keccak has been
addressed on both sides: masked designs have been proposed, for instance the
two-share software threshold implementation of Keccak-$f$ of Gaspoz and
Dhooghe~\cite{gaspoz2023}, while Bettale et al.~\cite{bettale2014} showed that a
first-order masked SHA-3 MAC can still be broken, by a nonlinear collision-correlation
attack, so masking alone does not place software Keccak out of reach.

In hardware, the leakage is dominated by the simultaneous switching of parallel
registers and is analysed under the Hamming-distance model. On unprotected designs,
Luo et al.~\cite{luo2014,luo2015} mounted correlation power analysis on FPGA
MAC-Keccak and recovered key bits from the first permutation round, and Samwel and
Daemen~\cite{samwel2017} reported the first DPA on Keyak, a Keccak-based sponge, on an
FPGA target. In contrast to software, work on \emph{protected} hardware Keccak has been
overwhelmingly constructive: secret-sharing masking was proposed by the designers
themselves~\cite{bertoni2010}; first- and second-order threshold implementations were
given by Bilgin et al.~\cite{bilgin2014} and Arribas et al.~\cite{arribas2018};
arbitrary-order masked cores followed with the domain-oriented masking of Gross et
al.~\cite{gross2017} and the low-latency $d{+}1$ construction of Zarei et
al.~\cite{zarei2021}; and Zhao et al.~\cite{zhao2024sha3} recently reduced the cost of
a first-order masked SHA-3. These are validated by leakage assessment (TVLA or
probing-model arguments) rather than by a demonstrated key recovery. Attacks that
actually break a masked hardware Keccak are, by comparison, scarce: the main
demonstrated result is the evaluation of the taped-out Zorro ASIC by Muehlberghuber et
al.~\cite{muehlberghuber2015}, which recovered the key from an early three-share
threshold implementation with roughly $70{,}000$ traces. To the best of our knowledge,
no higher-order key-recovery attack has been demonstrated against a masked hardware
Keccak as instantiated inside a post-quantum KEM, nor against the absorption of a
secret-dependent message into the masked sponge state; the setting we address in this
work.

\section{Target Implementation and Experimental Setup}
\label{sec:target}

\subsection{The Unified Masked ML-DSA/ML-KEM Architecture}
\label{subsec:target-arch}

The target is the unified, first-order masked \mldsa/\mlkem{} FPGA architecture of
Dobias et al.~\cite{twobirds}, which adds masking to the unprotected unified DiKy
design~\cite{diky}. The architecture uses a 96-bit datapath for polynomial
coefficients, processing eight \mlkem{} (or four \mldsa) coefficients per
cycle, and a 64-bit auxiliary datapath for the keccak component. This design shares hardware across the two
schemes through unified units for polynomial arithmetic, sampling, compression,
encoding, decoding and Keccak. First-order masking ($d=1$, two shares) is applied
to all components that process secret data; following the leakage analysis of
Azouaoui et al.~\cite{azouaoui2023}, only quantities that reveal nothing about the
secret (e.g.\ the high bits of $\mathbf{w}$ in \mldsa) are left unmasked. Linear
components (encode, decode, \texttt{poly\_mul}) are masked by duplicating the
datapath so both shares are processed in parallel, whereas the non-linear
components, \texttt{sec\_conversion}, \texttt{sec\_decompose},
\texttt{sec\_decoder}, \texttt{sec\_compare}, \texttt{sec\_sample\_cbd} and
\texttt{keccak}, use dedicated masked gadgets adapted from prior standalone
designs~\cite{fritzmann2021,coron2014}. The relevant attack surface for
key-recovery DPA is the \mlkem{} decapsulation (and \mldsa{} signing) phase, which
repeatedly processes the long-term secret under a static key. The authors evaluate
the design with the TVLA methodology (using SCALib, threshold $|t|=4.5$) at both
the component and full-phase levels and report no first-order leakage; the
corresponding fixed/random trace datasets are published alongside their
work~\cite{twobirds}.

\subsection{Masked Keccak}
\label{subsec:masked-keccak}

During decapsulation the decrypted message is produced by the masked decoder as two
Boolean shares, and in this shared form it is absorbed into the Keccak state described below.

The Fujisaki--Okamoto transform of \mlkem{} uses the Keccak-based hash
$G=\mathrm{SHA3\text{-}512}$ to derive the shared key and the re-encryption
randomness from the decrypted message during decapsulation (line~2 of
Algorithm~\ref{alg:decaps}). SHA3-512 is a sponge construction over the $1600$-bit
Keccak-$f$ permutation with rate $r=576$ bits and capacity $c=1024$ bits: the input
is split into $r$-bit blocks, each XORed into the state and followed by an
application of Keccak-$f$, after which the digest is read from the state.

Each round of Keccak-$f$ consists of five steps, only one of which, $\chi$, is non-linear. The target carries the entire
$1600$-bit state as two Boolean shares~\cite{twobirds}: the four linear steps,
together with the XOR of each input block into the state during absorption are
applied to each share independently. The non-linear $\chi$ step, the only one that
combines the shares, is implemented following Fritzmann et al.~\cite{fritzmann2021}
with the two-share masked construction of Bertoni et al.~\cite{bertoni2010}; it is
evaluated sequentially, with register stages inserted between its sub-computations,
so that every intermediate variable remains independent of the unmasked state and
first-order security is preserved. Absorption and squeezing operate in $64$-bit
transactions, while each round is computed over the full $1600$-bit state.

\subsection{Measurement Setup}
\label{subsec:setup}

We evaluate the design on a ChipWhisperer CW305 board (Xilinx Artix-7-100T target),
measuring the target's power consumption through the board's on-board shunt during
\mlkem{} decapsulation, using a \Scope~oscilloscope. The target runs at 25~MHz and traces are captured at 500~MS/s. The traces are then resampled from 20 samples per clock cycle to two samples per clock cycle, after digital low-pass filtering. We use two trace sets acquired on the same platform: a \emph{profiling} set with randomized secret keys querying randomized encapsulated messages (\Nprof~traces), and an \emph{attack} set with a single fixed secret key (\Natt~traces per polynomial) and chosen ciphertext queries, for a total of \Ntraces~traces.

The communication with the device is carried over UART, and the trigger window spans from the beginning of the message decoding to the beginning of the message re-encryption.


\subsection{Attacker Model}
\label{subsec:attacker}
We assume an adversary with physical access to the device, able to measure its
power consumption during decapsulation and to query it repeatedly with chosen
ciphertexts under a fixed long-term secret key. Since the RTL description of
the target is public~\cite{twobirds}, we further assume white-box knowledge of the
design, which allows the relevant clock cycles of key operations to be located within a trace.

\section{Leakage Analysis}
\label{sec:leakage}

\subsection{Leakage Characterisation}
\label{subsec:characterisation}

\begin{figure}[h]
    \centering
    \includegraphics[width=0.5\linewidth]{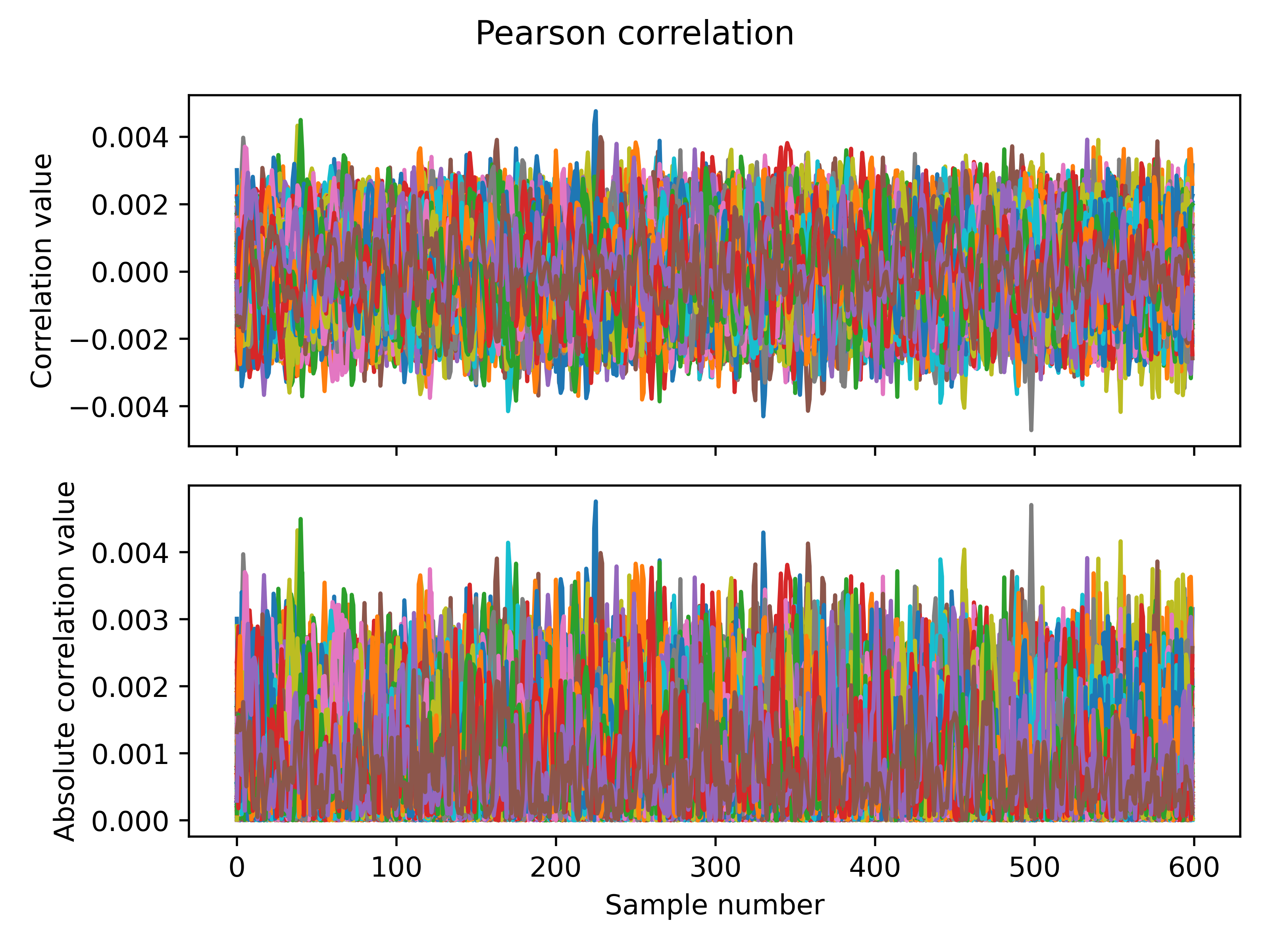}
    \caption{Pearson correlation between the traces and the message bit values. With sign at the top, and in absolute value in the bottom.}
    \label{fig:correlation1}
\end{figure}

We characterise the leakage over the trace segment spanning message decoding, the
B2A mask domain conversion and the $G(m\,\|\,H(pk))$ absorb, using 1M power traces
captured on the CW305 target. In the characterization set each trace has a unique secret 
key and we decapsulate a random message, which is known. For each message bit we compute 
Pearson's correlation between the traces and the bit value. At first order the 
correlation stays within the noise band across the whole window, showing no exploitable 
dependency and consistent with the first-order security reported for the design~\cite{twobirds}, 
see Figure~\ref{fig:correlation1}. When the traces are preprocessed at second order (centered to 
their mean and squared) a clear correlation peak appears at the samples corresponding to 
the message absorption. The dependency is therefore present only at second order.

\begin{figure}[h]
    \centering
    \begin{subfigure}[b]{0.44\textwidth}
        \centering
        \includegraphics[width=\linewidth]{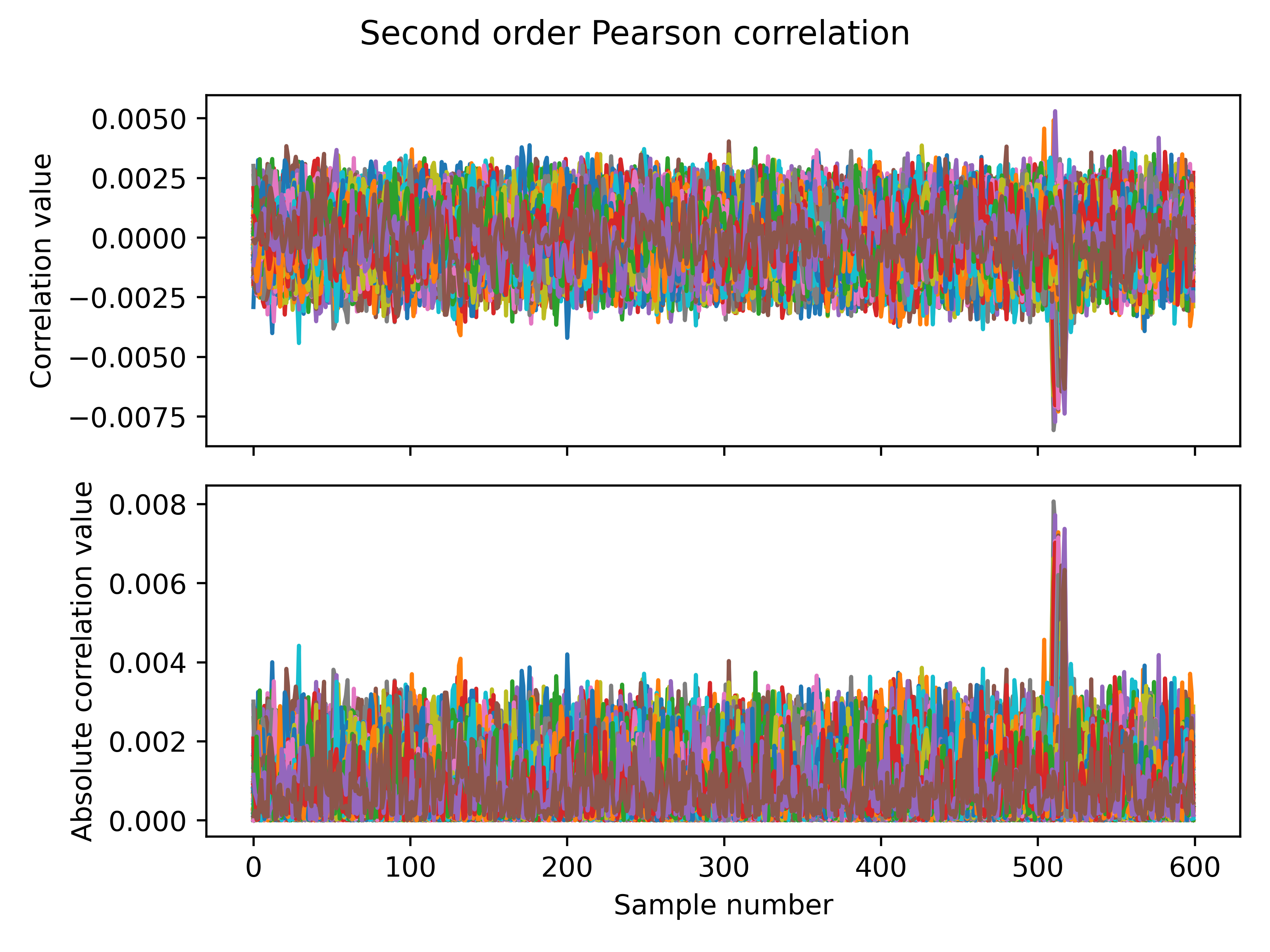}
        \caption{Whole trace.}
        \label{fig:correlation2:whole}
    \end{subfigure}
    \hfill
    \begin{subfigure}[b]{0.44\textwidth}
        \centering
        \includegraphics[width=\linewidth]{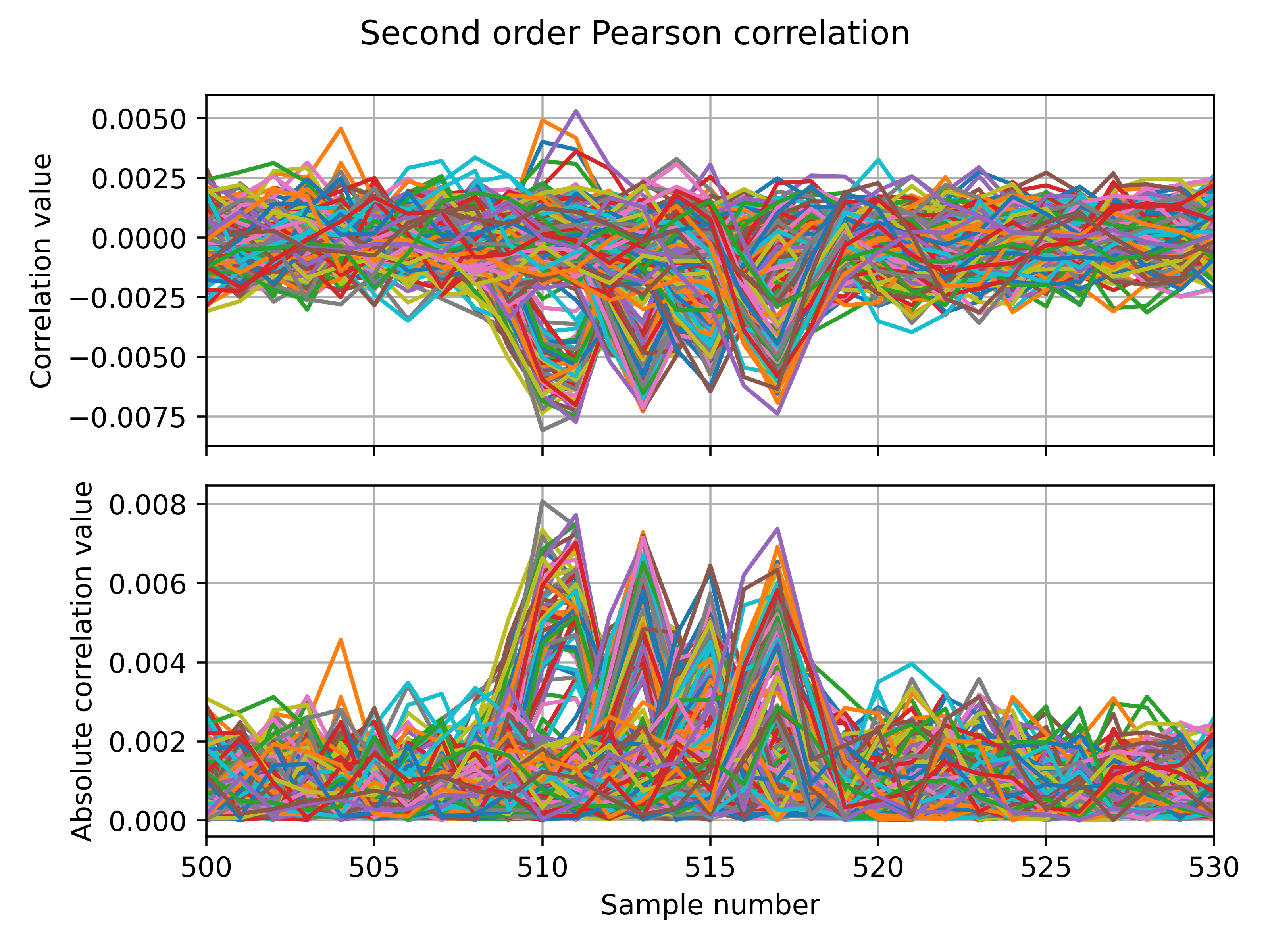}
        \caption{Zoomed around the leakage.}
        \label{fig:correlation2:zoom}
    \end{subfigure}
    
    \caption{Pearson correlation between the mean-free-squared traces and the message bit values. With sign at the top, and in absolute value in the bottom.}
    \label{fig:correlation2}
\end{figure}

The peak localises to the four consecutive clock cycles in which the four message
lanes are XORed into the freshly initialised Keccak state
(Section~\ref{subsec:root-cause}). Both the RTL simulation and the correlation peaks say that the
leakage happens \{255, 256, 257, 258\} clock cycles after the trigger signal has been fired.
The agreement between this measured point of interest and the RTL absorb schedule places the 
origin of the leak firmly in the masked absorption.

In conclusion, the implementation is first order secure as it claims to be, but can be defeated with a second order attack.

\subsection{Root Cause}
\label{subsec:root-cause}

The leakage originates in the masked absorption of the decrypted message into the
Keccak state during the Fujisaki--Okamoto re-encryption $G(m\,\|\,H(pk))$. The
recovered message is held as two Boolean shares in a scratchpad and streamed into
the permutation as four $64$-bit lanes; each lane is absorbed by a share-wise
exclusive-or into the state register, \texttt{reg\_s}\,$\leftarrow$\,\texttt{reg\_s}
$\oplus$ \texttt{msg}, applied to both shares. Because the two shares of a lane are
written in the \emph{same} clock cycle, their switching activity is summed into a
single leakage sample; the masks cancel in the mean but not in the variance, so the
Hamming weight of the unmasked message word is exposed at second order
(Section~\ref{subsec:characterisation}). As SHA3-512 has a rate of nine lanes, the
eight-lane input $m\,\|\,H(pk)$ forms a single absorb block, and the entire
$256$-bit message is written into a freshly initialized state, so every message coefficient exhibits this transition within the same trace.

\begin{figure}[h]
    \centering
    \includegraphics[width=0.9\linewidth]{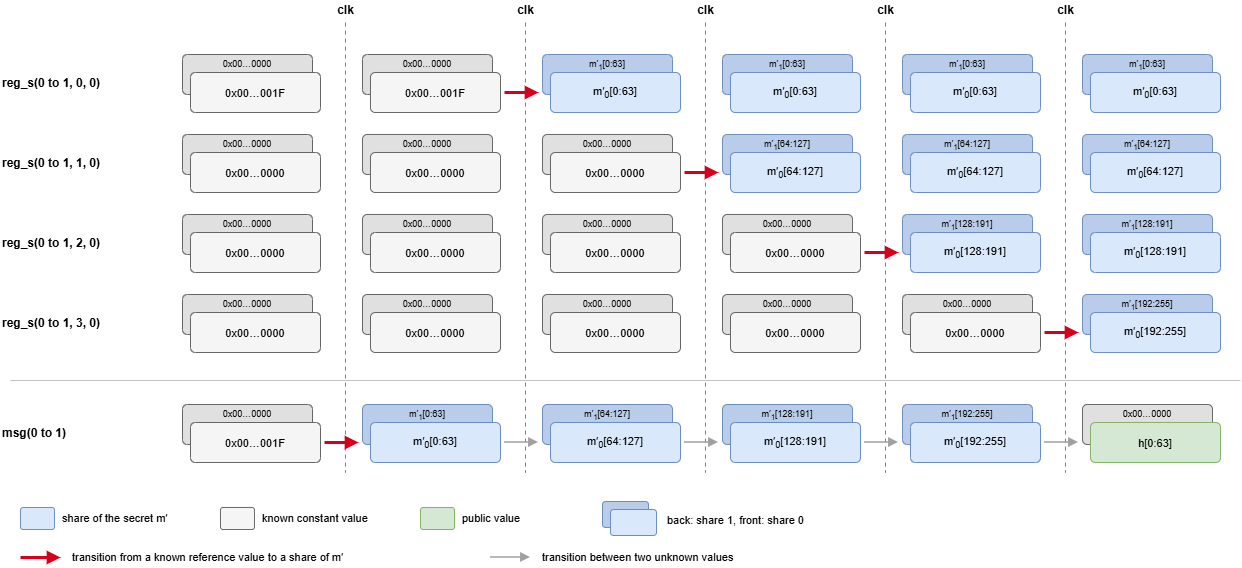}
    \caption{Register transitions in the Keccak implementation of \cite{twobirds}.}
    \label{fig:transitions}
\end{figure}

Because the two Boolean shares of a message bit are written into the
state register in the same clock cycle, the register transition from its zero reference
has Hamming distance $\{0,2\}$ when the bit is $0$ and $1$ when the bit is $1$: the two
classes have equal expected value ($1$ in both cases) and differ only in variance ($1$
versus $0$).

Being a register transition, the leak is a Hamming \emph{distance}, and its polarity
depends on the value each state lane holds immediately before the absorb. Three of
the four message lanes, bits 64 to 255 of the message, transition from a zeroed state. 
The first lane instead transitions from the constant \texttt{0x000000000000001f}: 
this is the SHAKE-256 domain-separation byte. In the decapsulation schedule, the implicit-rejection term $J(z\,\|\,c)$ is calculated before, and its domain separation byte is left in the \texttt{msg} register. Then, when G arms its message block, \texttt{msg\_first} <= '1', and while the permutation stalls, waiting for the message to be decoded it takes the idle path. In this path the state register is zeroed $\texttt{reg\_s}\leftarrow 0$, and the constant is stamped $\texttt{reg\_s}(0/1,0,0)\leftarrow\texttt{msg}(0/1)$. The reference is therefore, identical across every decapsulation and independent of the key, ciphertext, message and masks.

Due to the discrepancy of the reference bit values across the bit positions, we predict that 
the sign of the correlation will differ: The first 5 bits (positions \{0,\dots,4\}) will have the opposite sign from the rest. The bits whose reference is 0 will have a zero variance
class for the value 1 (HD = 1 in all cases) and a nonzero variance class for the value 0 (HD = \{0, 2\}).
On the other hand, the bits whose reference is 1 will have inverted cases: a zero variance
class for the value 0 (HD = 1 in all cases) and a nonzero variance class for the value 1 (HD = \{0, 2\}).

\section{Attack}
\label{sec:attack}

\subsection{Attack Strategy}
\label{subsec:strategy}

Our goal is to recover the coefficients $s\in\{-2,\dots,2\}$ of the long-term
secret $\mathbf{s}$ of ML-KEM-768. The attack proceeds in three steps: we identify
an exploitable second-order leak in the masked datapath, force it to depend on a
single secret coefficient through chosen ciphertexts, and build a per-coefficient second order correlation distinguisher that recovers the whole key.

The operation that we target is the hashing of the deciphered message during decapsulation (Line 2, Algorithm~\ref{alg:decaps}). In this operation the deciphered message is XORed into the keccak state.

The component we target, \texttt{keccak}, is first-order masked and processes 64 bits per clock cycle
(Section~\ref{sec:target}). As in any parallel hardware, the switching power of its
registers is governed by the Hamming distance of their
transitions~\cite{blink}, and this Hamming distance leaks at \emph{first} order. In
the masked datapath, however, the transition depends on the message through both of
its Boolean shares: for a fixed message bit the admissible share configurations are
equiprobable and symmetric, so the bit leaves the \emph{mean} of the transition's
Hamming distance unchanged and alters only its \emph{variance}. The message bit is
therefore exposed only at \emph{second} order, even though the underlying Hamming
distance leaks at first order. This asymmetry structures the attack: during
profiling the shares are known, so the strong first-order Hamming-distance leakage
can be used to locate the leaking samples, whereas in the attack the shares are
unknown and the bit must be recovered from the second-order component
alone. Consequently, if the per-cycle Hamming distance can be made to depend on a
\emph{single} secret-derived bit while every other contributing bit is held fixed or uniformly random,
that bit becomes recoverable by a second-order attack. The chosen-ciphertext
message-recovery paradigm~\cite{xu2021,ravi2020,rajendran2023,blink} provides the
means to arrange exactly this dependence.

To make the per-cycle Hamming distance depend on one secret coefficient, we control
the decrypted message through the ciphertext. Using a single-coefficient
$\mathbf{u}=\{k_u X^{0}, ~0, ~0\}$ the decoded message bits reduce to
\begin{align}
  \label{eq:guessbit}
  w[i] &\;=\; (v[i]-k_u\,s[i])\bmod q,\\
  m[i] &\;=\; Compress_1(w[i]).
\end{align}

With this approach we have the freedom of choosing the value of $v$, at each position $i$ independently.

The choice of $k_u$ and of the set of $v$ values is governed by two constraints.
First, ciphertext compression: the coefficients of $\mathbf{u}$ and $v$ are
transmitted with only $d_u$ and $d_v$ bits ($d_u=10$, $d_v=4$ for ML-KEM-768), so
after decompression $v$ is restricted to $2^{d_v}=16$ levels and $k_u$ is
correspondingly quantised. Second, and in contrast to a message-recovery
\emph{oracle}~\cite{blink}, which needs only the non-target positions to decode to
$0$ and hence admits an arbitrarily small $k_u$, our correlation distinguisher
requires the leakage classes to be \emph{balanced} in Hamming weight, so that the
CPA is not confounded by an activity difference between secret values. We therefore
encode each secret value $s\in\{-2,\dots,2\}$ as a length-$10$ binary
\emph{codeword}, one bit per chosen ciphertext, as listed in
Table~\ref{tab:kv-schedule}. The five codewords all have constant Hamming weight
$5$ and pairwise minimum distance $2$. The smallest $k_u$ admitting such a schedule under the compression constraint is $k_u=208$.

\begin{table}[h]
\centering
\caption{Chosen-ciphertext schedule ($k_u=208$): the decoded message bit for each
possible value of the target secret coefficient $s$. Each row is one choice of $v$;
the column of bits for each $s$ is its codeword.}
\label{tab:kv-schedule}
\begin{tabularx}{\textwidth}{|C|C|C|C|C|C|C|}
\cline{3-7}
\multicolumn{2}{c|}{} & \multicolumn{5}{c|}{$s$} \\
\hline
$k_u$ & $v$ & $-2$ & $-1$ & $0$ & $1$ & $2$ \\
\hline
208 & 0    & 0 & 0 & 0 & 0 & 0 \\
208 & 624  & 1 & 0 & 0 & 0 & 0 \\
208 & 832  & 1 & 1 & 0 & 0 & 0 \\
208 & 1040 & 1 & 1 & 1 & 0 & 0 \\
208 & 1248 & 1 & 1 & 1 & 1 & 0 \\
208 & 2705 & 0 & 0 & 0 & 0 & 1 \\
208 & 2497 & 0 & 0 & 0 & 1 & 1 \\
208 & 2289 & 0 & 0 & 1 & 1 & 1 \\
208 & 2081 & 0 & 1 & 1 & 1 & 1 \\
208 & 1665 & 1 & 1 & 1 & 1 & 1 \\
\hline
\end{tabularx}
\end{table}

\begin{figure}[h]
\centering
\includegraphics[width=0.8\textwidth]{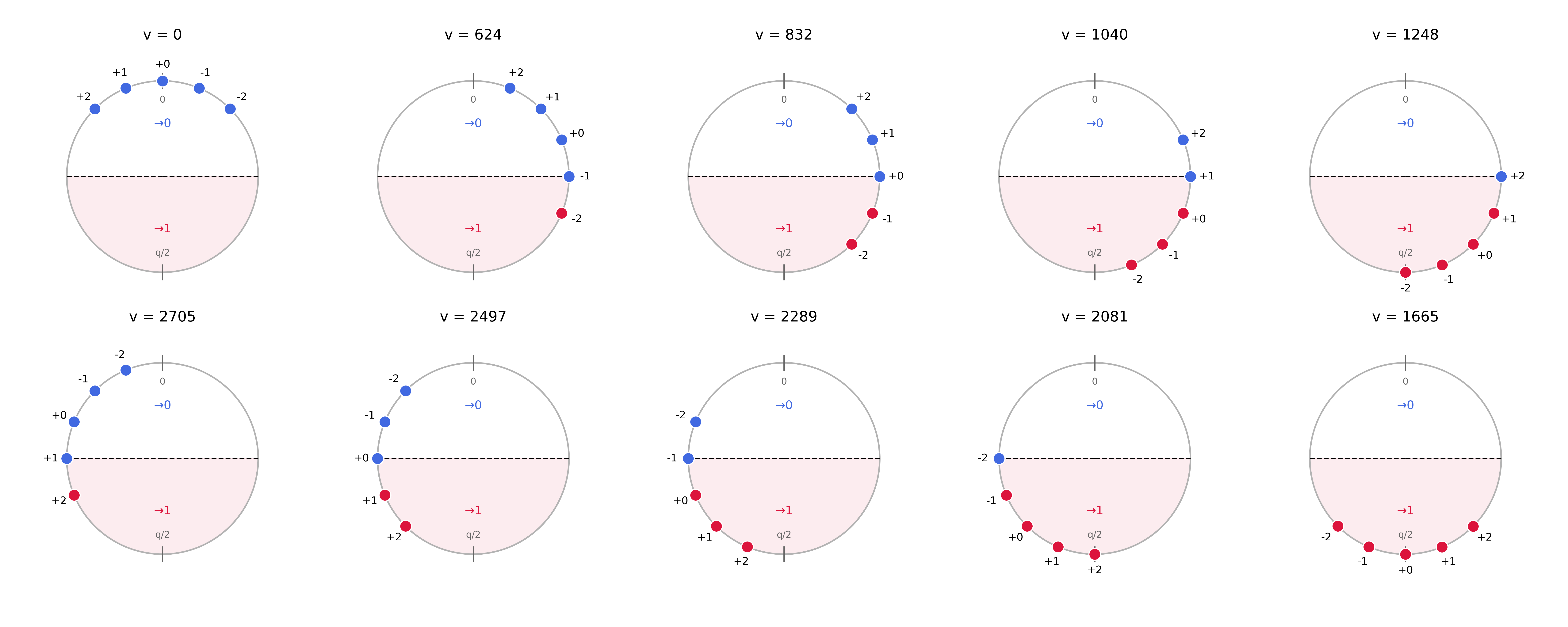}
\label{fig:w_rings_cca}
\caption{Decoded message bit for each possible value of the target secret coefficient s, for each $k_u = 208$ and $v$ combination. The red dots are bits decoded to 1, and the blue dots are bits decoded to 0.}
\end{figure}

In the attack only the ciphertext is controlled, and we resort to a second-order CPA distinguisher over the secret hypotheses. Because of the freedom of choosing independent values for each $v$ position, for each index, we schedule the values of Table~\ref{tab:kv-schedule} randomly. In other words, for a given trace the ciphertext is composed of a singular value $\mathbf{u}$, and $v$ whose values are randomly chosen from the available values. We also ensure, that for a given index, there is an equal amount of traces for each value of $v$. This way we ensure that bit and ciphertext classes are balanced, and independent for each index.

During the attack stage we target each index independently, so it is possible to attack a whole
polynomial from a single set of traces. For a hypothesis $s$ we predict, for
every trace, the decoded message bit from that trace's $v$ using the Equation~\eqref{eq:guessbit}.
Because this is a second-order CPA, we process each trace with a centered (mean-free) square
$\tilde\ell_{n,i}=(\ell_{n,i}-\bar\ell_i)^2$, and compute the correlation
$\rho_j(s)$ between $\tilde\ell$ and the predicted bits $\hat b$ across the trace
set, at each point of interest $j$. Because the predicted bit varies across traces
with $v$, at the true $s$ this second-order correlation is driven by the
variance difference between the bit-conditional leakage distributions, whereas a
wrong $s$ predicts a mismatched bit sequence. Finally, we select the candidate that 
has the highest absolute correlation value at the selected point of interest. Since no two
coefficients share message bits, a recovery error at one position cannot propagate
to another. A priori we do not know the expected sign of the correct coefficients correlation, although a characterisation set can be used to determine it, that is why we rely on the absolute value.

We locate the leaking samples in two independent ways. The first approach consists of 
making an RTL simulation of a decapsulation, and identifying in which clock cycles the target transitions happen.
The second approach relies on using a profiling set where the message bits are known and 
calculating the second order correlation and selecting the peaks with most correlation. 
The point of interest selection is aided by the fact that it is known, from the source code,
that the 64 bit transactions are processed in four back-to-back clock cycles.

The construction so far recovers only one polynomial of $s$. The polynomial of $\mathbf{u}$ carrying $k_u$ selects which of the $k$ secret polynomials is targeted. Thus, this attack needs 3 decapsulation sets to recover the full secret key for ML-KEM-768; $u$ = \{$k_u$, 0, 0\}, $u$ = \{0, $k_u$, 0\} and $u$ = \{0, 0, $k_u$\}. Finally, because the FO
re-encryption check validates the whole key at once, individual coefficients cannot
be verified in isolation. However, a failed full key recovery attack can be used for hints.

To turn the per-coefficient CPA scores into a full secret key we apply a light
key-enumeration step that never requires knowing \emph{which} coefficients were
recovered incorrectly. For each of the $k\cdot n = 768$ secret coefficients the
distinguisher yields a ranked list of candidate values with absolute correlations
$\rho_1 \ge \rho_2 \ge \cdots$; the baseline key $\hat{\mathbf{s}}$ is the
per-coefficient arg\,max, and every coefficient is assigned a confidence score.
The natural score is the correlation \emph{margin} $m = \rho_1 - \rho_2$: a
genuinely resolved coefficient wins by a clear margin, whereas a recovery error is
precisely a near-tie in which a wrong hypothesis narrowly overtakes the correct
one. Candidate keys are then enumerated in increasing order of total flip cost and 
each is tested against the target public key $(\mathbf{A},\mathbf{t})$ through 
the exact LWE relation $\mathbf{t} = \mathbf{A}\mathbf{s} + \mathbf{e}$: a 
candidate $\mathbf{s}$ is
accepted if the implied error $\mathbf{e} = \mathbf{t} - \mathbf{A}\mathbf{s}$ is
CBD-small, i.e. every coefficient of $\mathbf{e}$, reduced to its centered
representative modulo $q$, lies in $[-\eta,\eta]$. This oracle is unambiguous: the
true key yields exactly the centered binomial error, while any incorrect key gives
an essentially uniform residual. As exactly
the $F$ failed coefficients must be flipped and these are the $F$ cheapest flips,
the correct key surfaces after $\approx 2^{F}$ public-key checks.

\subsection{Experimental Results}
\label{subsec:results}

\begin{figure}[h]
    \centering
    \begin{subfigure}[b]{0.47\textwidth}
        \centering
        \includegraphics[width=\linewidth]{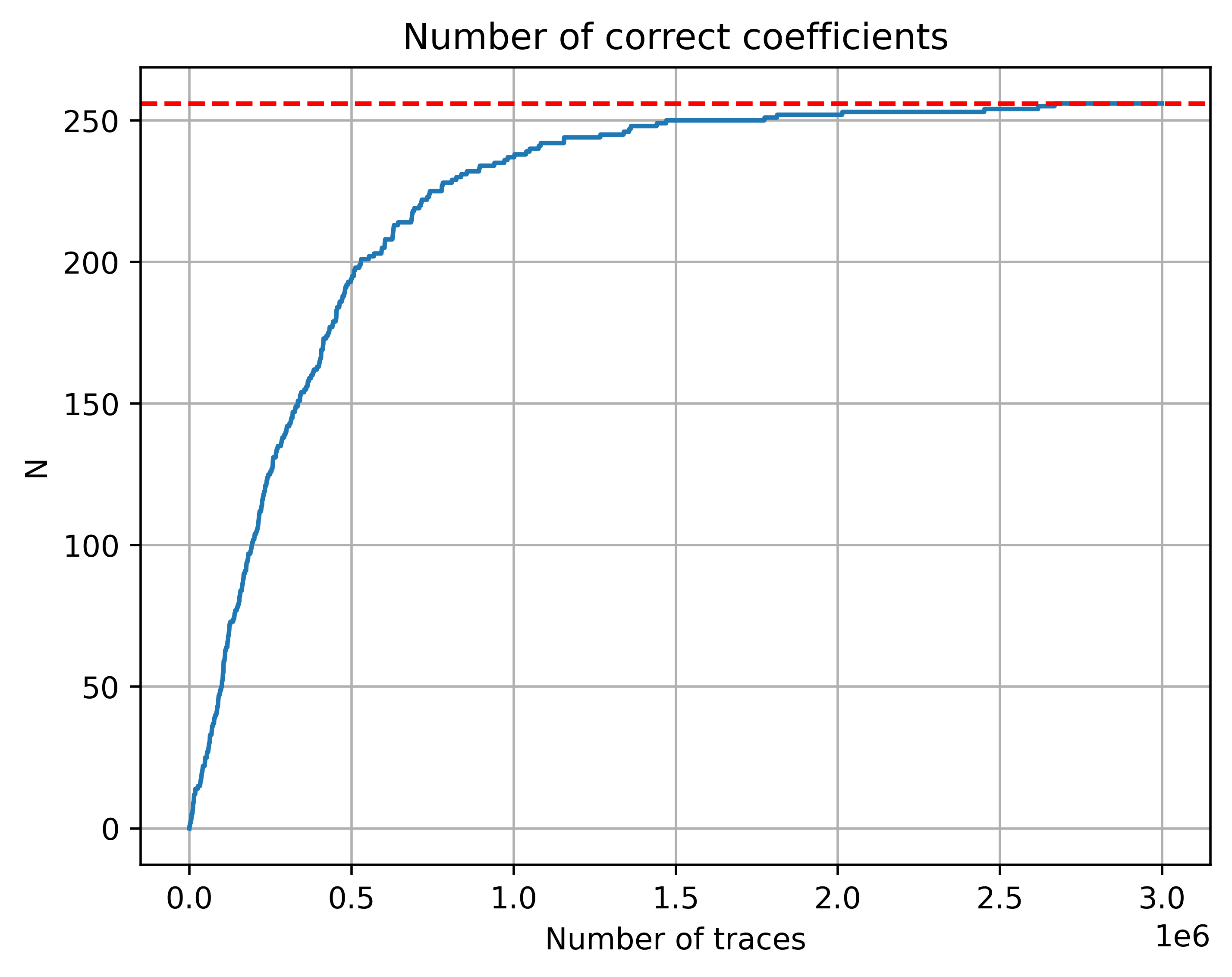}
        \caption{Polynomial 0}
        \label{fig:n_coeffs_CPA:img0}
    \end{subfigure}
    \hfill
    \begin{subfigure}[b]{0.47\textwidth}
        \centering
        \includegraphics[width=\linewidth]{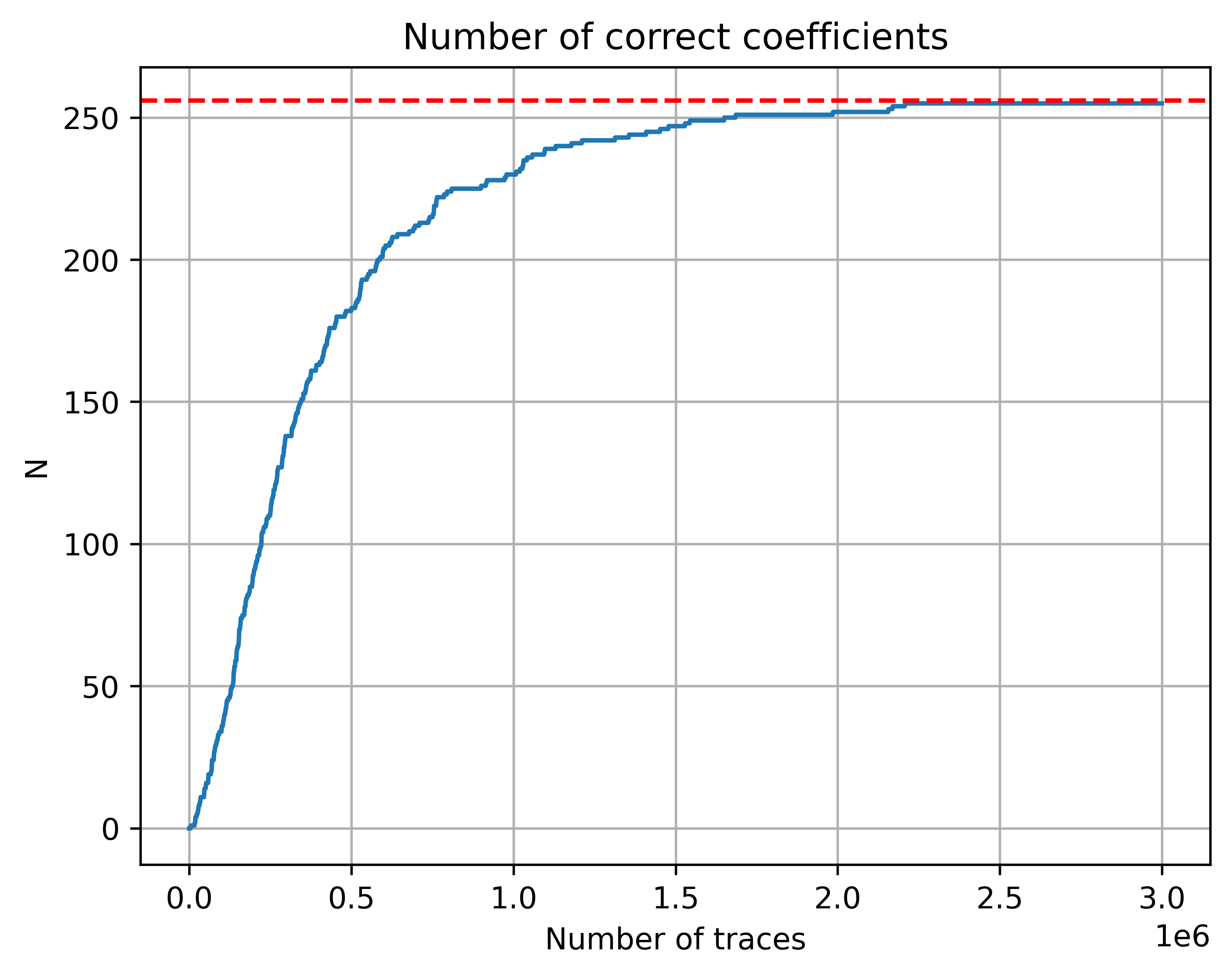}
        \caption{Polynomial 1}
        \label{fig:n_coeffs_CPA:img1}
    \end{subfigure}
    \hfill
    \begin{subfigure}[b]{0.47\textwidth}
        \centering
        \includegraphics[width=\linewidth]{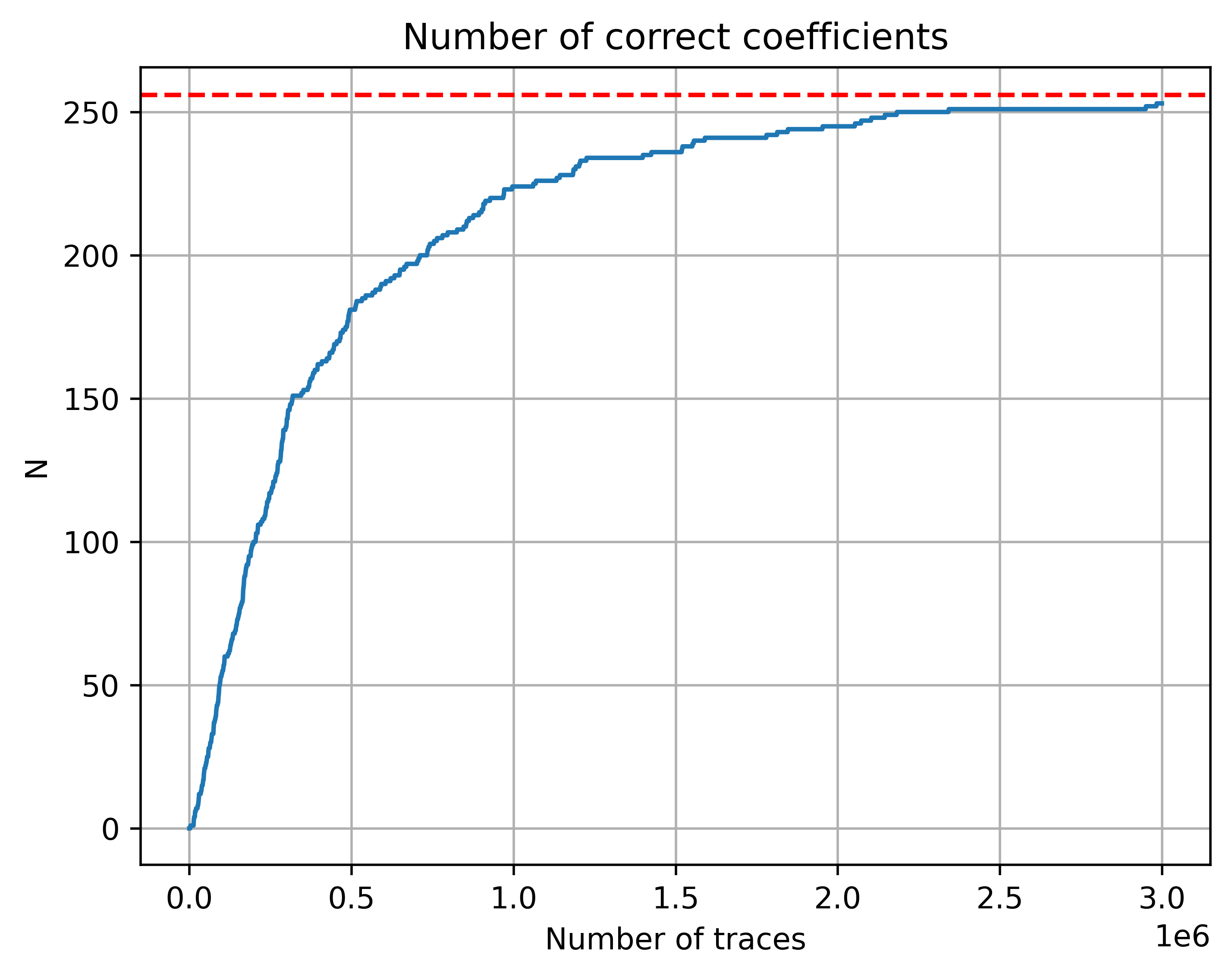}
        \caption{Polynomial 2}
        \label{fig:n_coeffs_CPA:img2}
    \end{subfigure}

    \caption{Number of correctly guessed coefficients as a function of the number of
    used traces. The dashed red line sits at $N = 256$, meaning full polynomial recovery.}
    \label{fig:n_coeffs_CPA}
\end{figure}

The trace capture campaign took \Tacquisition~hours, with less than 5 minutes of analysis time. The success rate for the full key recovery has been $SR = 100\%$, recovering all 768 coefficients correctly, with \Ntraces~traces. In Figure~\ref{fig:n_coeffs_CPA} we show how many coefficients are guessed correctly depending on the number of used traces. As we discussed in the previous subsection, we target each polynomial independently, so we have three sets of \Natt~traces.

As it is shown on the Figure~\ref{fig:n_coeffs_CPA}, we recover 764 out of the 768 total coefficients only with the CPA step. After running the key enumeration step, we are able to recover the full secret key in 45 enumerated keys. Analyzing the results, it can be seen that most coefficients are recovered with relatively small trace counts, but the last few coefficients need a large number of traces to converge.

\begin{figure}[h]
    \centering
    \begin{subfigure}[b]{0.24\textwidth}
        \centering
        \includegraphics[width=\linewidth]{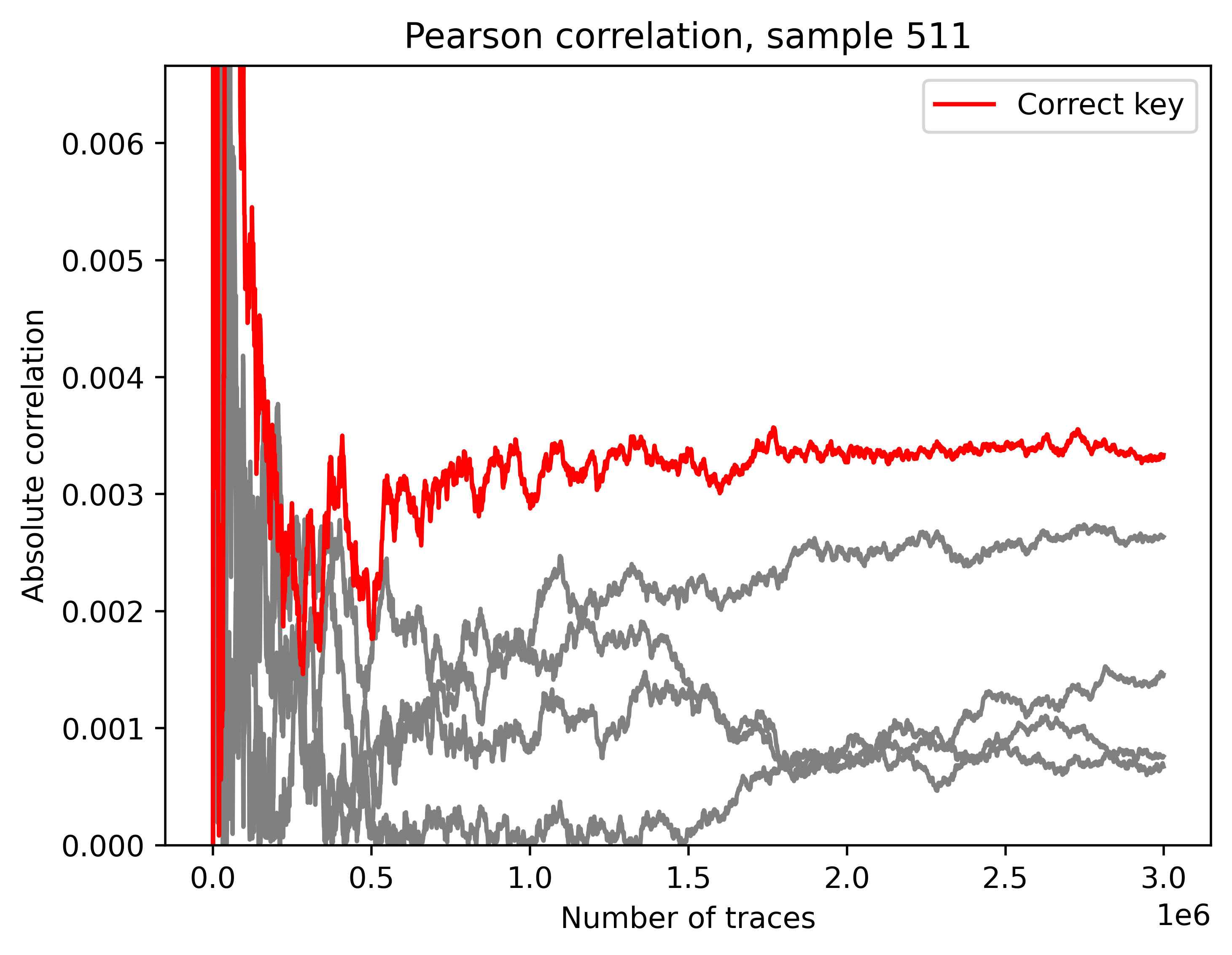}
        \caption{Bit 0}
        \label{fig:cpa_evo:img1}
    \end{subfigure}
    \hfill
    \begin{subfigure}[b]{0.24\textwidth}
        \centering
        \includegraphics[width=\linewidth]{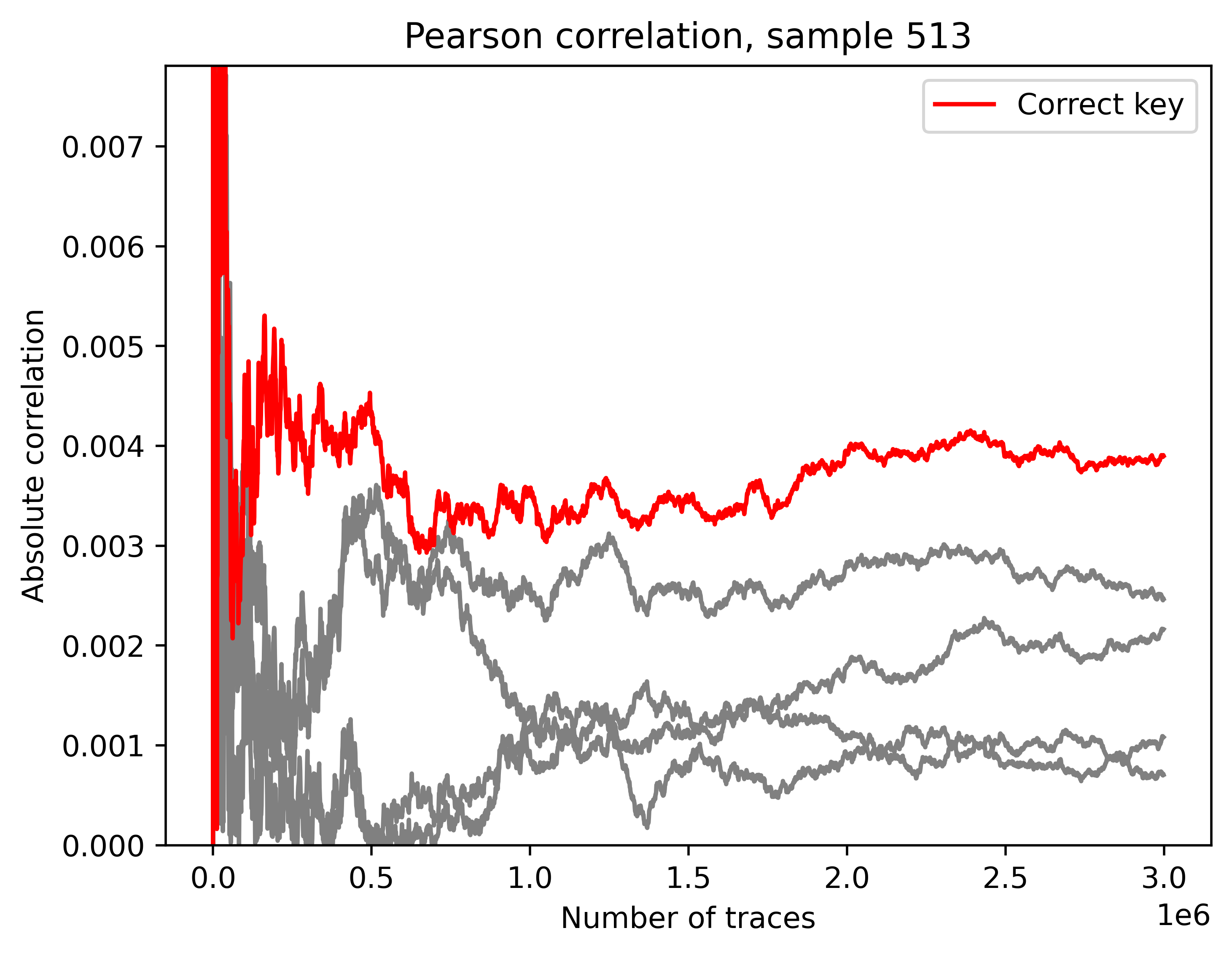}
        \caption{Bit 64}
        \label{fig:cpa_evo:img2}
    \end{subfigure}
    \hfill
    \begin{subfigure}[b]{0.24\textwidth}
        \centering
        \includegraphics[width=\linewidth]{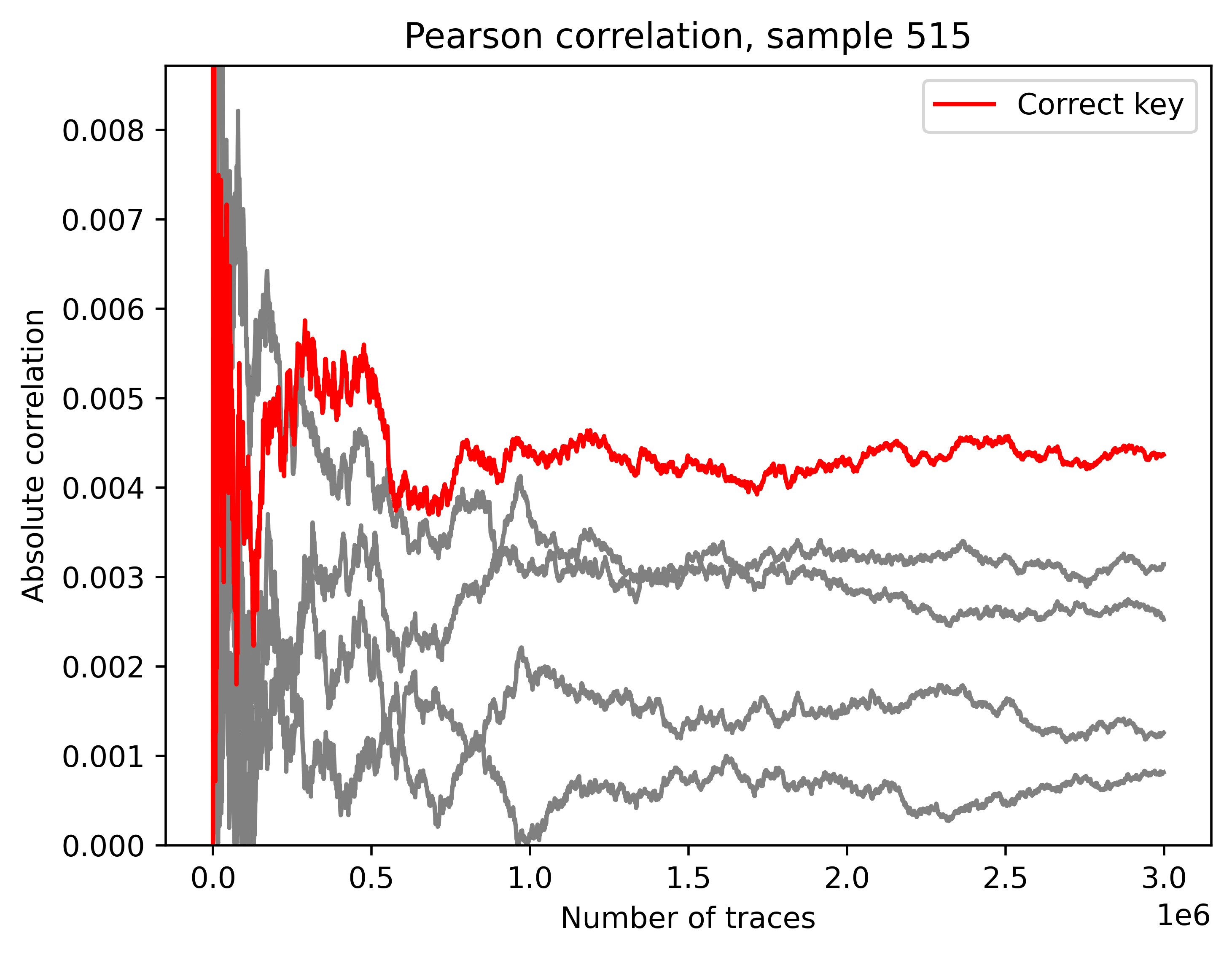}
        \caption{Bit 128}
        \label{fig:cpa_evo:img3}
    \end{subfigure}
    \hfill
    \begin{subfigure}[b]{0.24\textwidth}
        \centering
        \includegraphics[width=\linewidth]{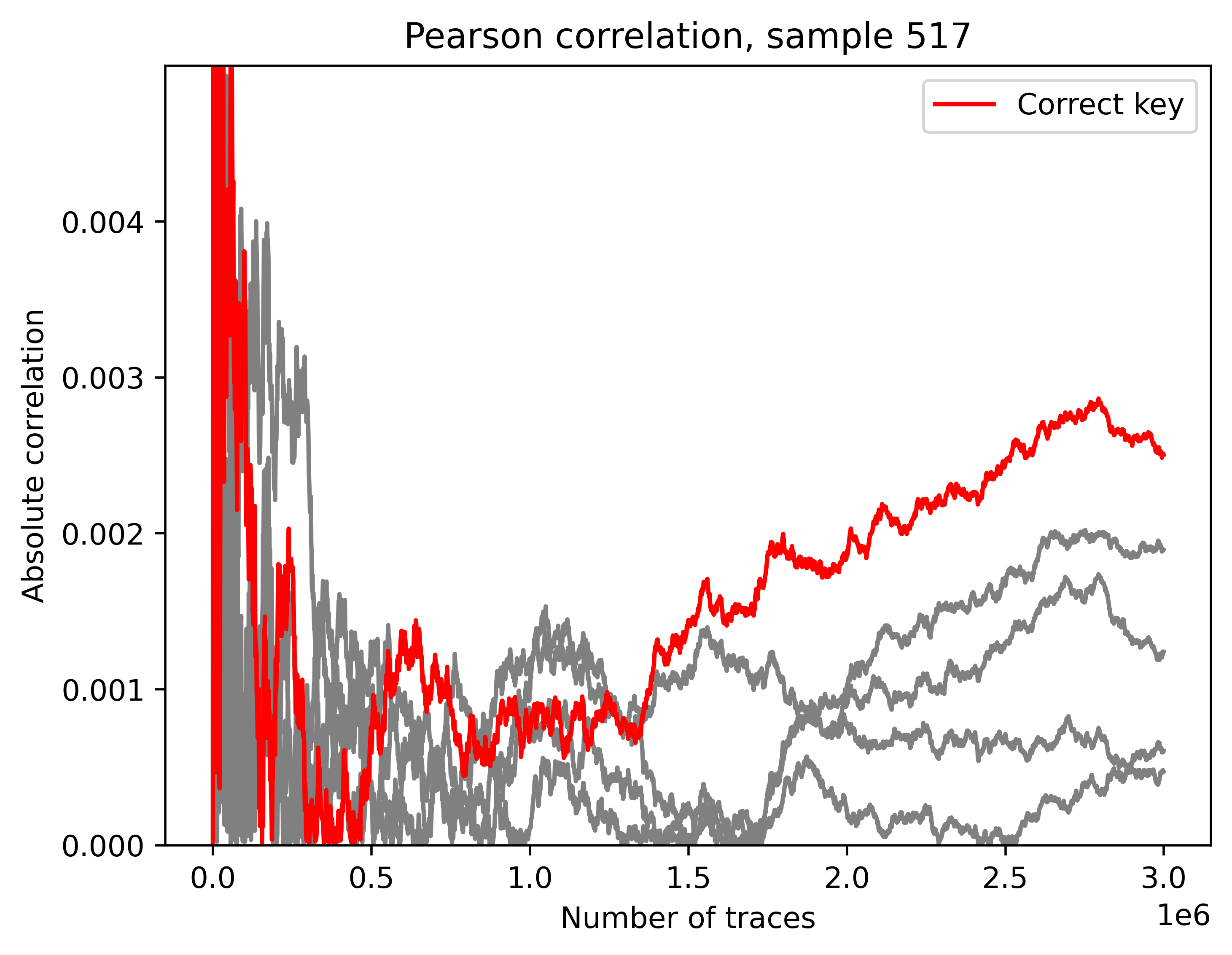}
        \caption{Bit 192}
        \label{fig:cpa_evo:img4}
    \end{subfigure}
    
    \caption{Absolute correlation value as a function of the number of used traces, at the point of interest, for the first bit of each transaction. In red, the correlation with the correct coefficient guess, in grey the incorrect coefficient guesses.}
    \label{fig:cpa_evo}
\end{figure}

In the Figure~\ref{fig:cpa_evo} we show how the correlation value changes, as more traces are used. 

\begin{figure}[h]
    \centering
    \begin{subfigure}[b]{0.24\textwidth}
        \centering
        \includegraphics[width=\linewidth]{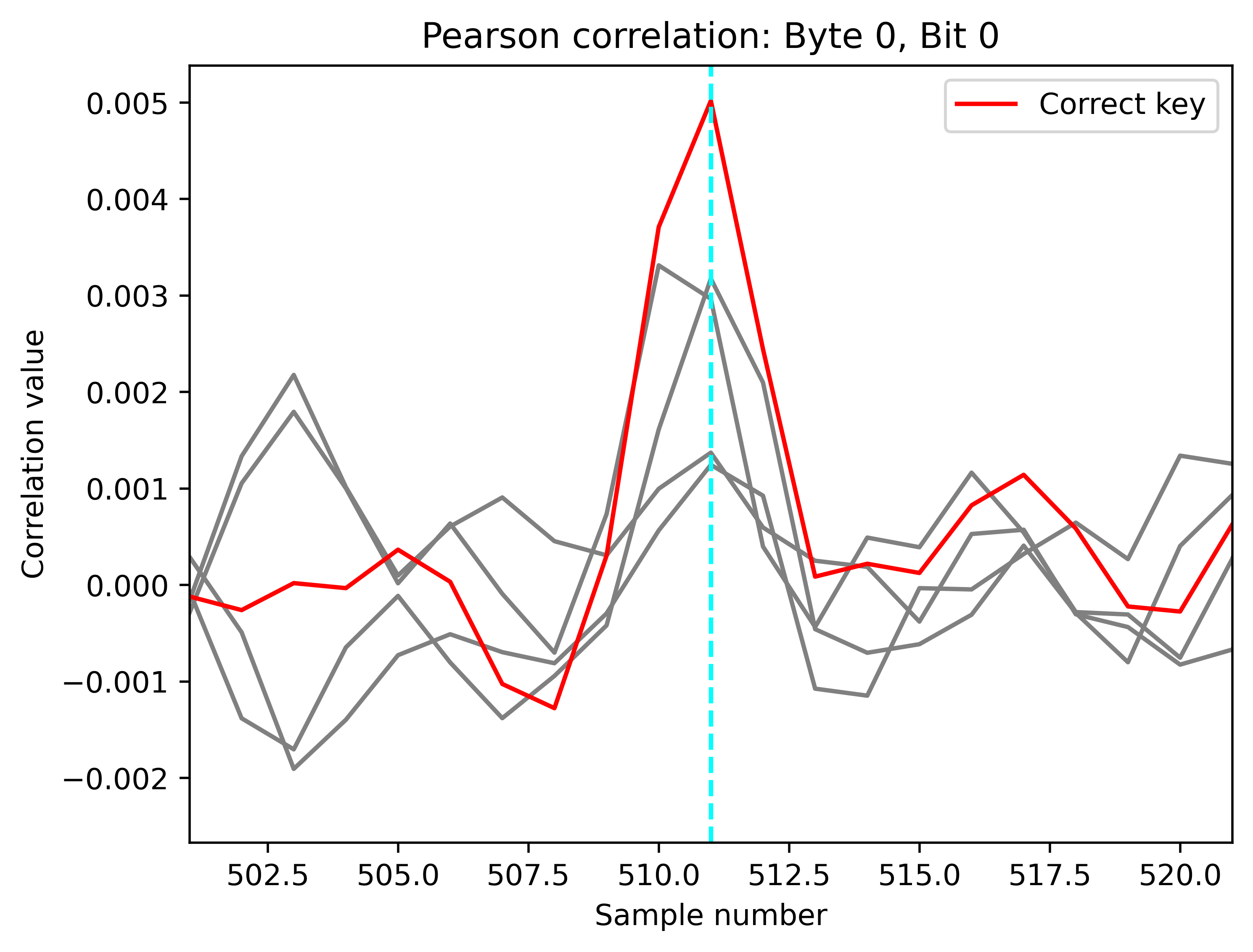}
        \caption{Bit 0}
        \label{fig:cpa_sign:img1}
    \end{subfigure}
    \hfill
    \begin{subfigure}[b]{0.24\textwidth}
        \centering
        \includegraphics[width=\linewidth]{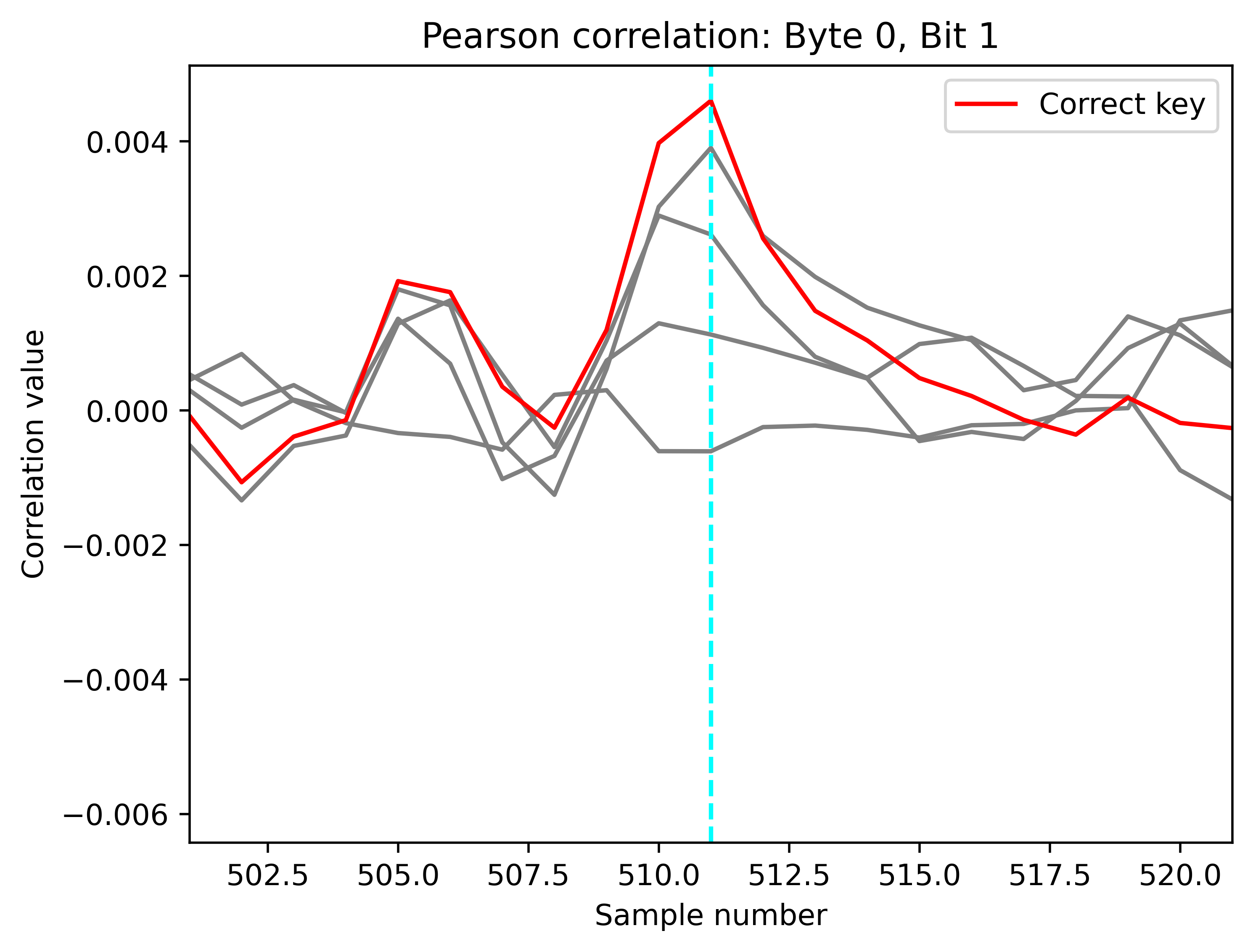}
        \caption{Bit 1}
        \label{fig:cpa_sign:img2}
    \end{subfigure}
    \hfill
    \begin{subfigure}[b]{0.24\textwidth}
        \centering
        \includegraphics[width=\linewidth]{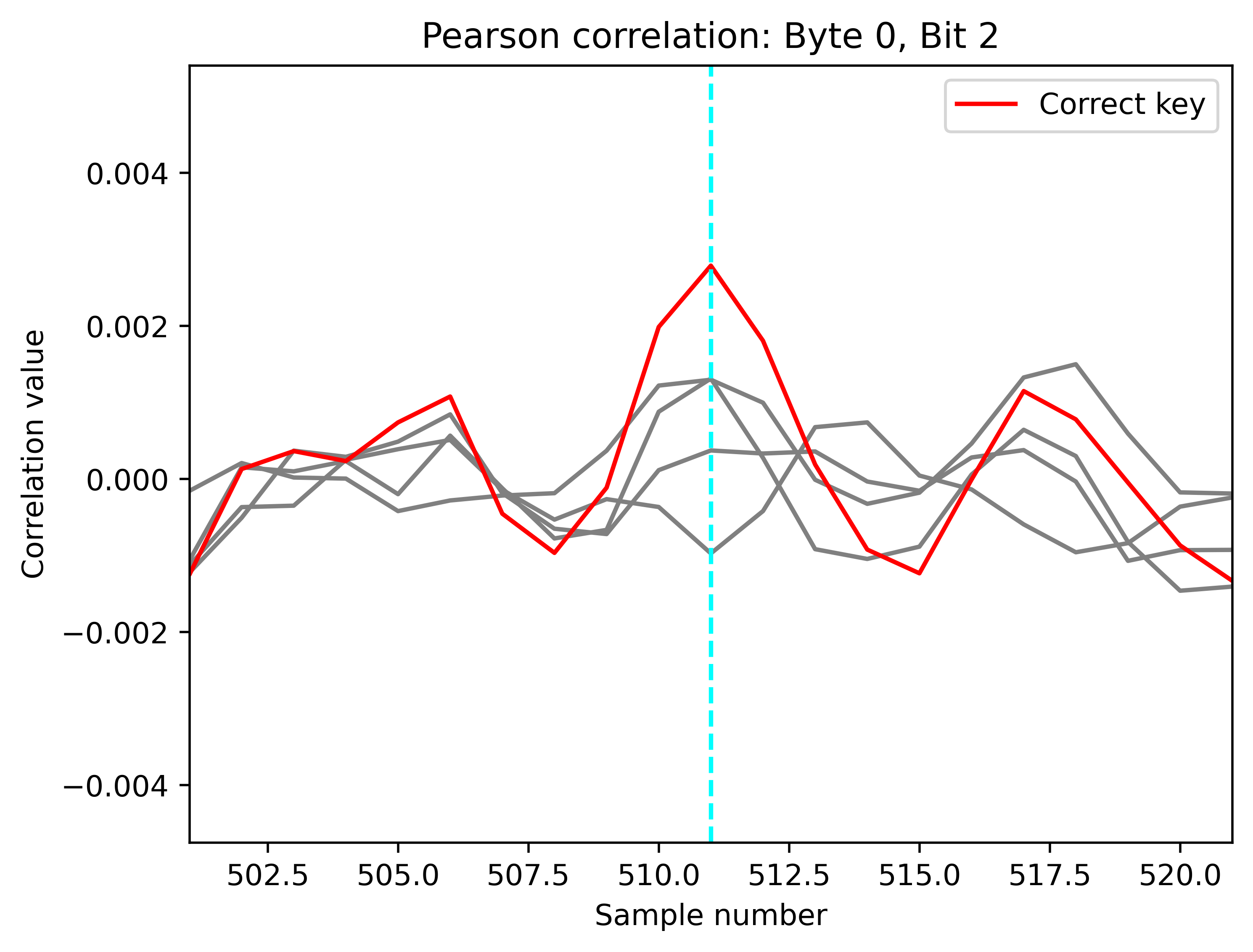}
        \caption{Bit 2}
        \label{fig:cpa_sign:img3}
    \end{subfigure}
    \hfill
    \begin{subfigure}[b]{0.24\textwidth}
        \centering
        \includegraphics[width=\linewidth]{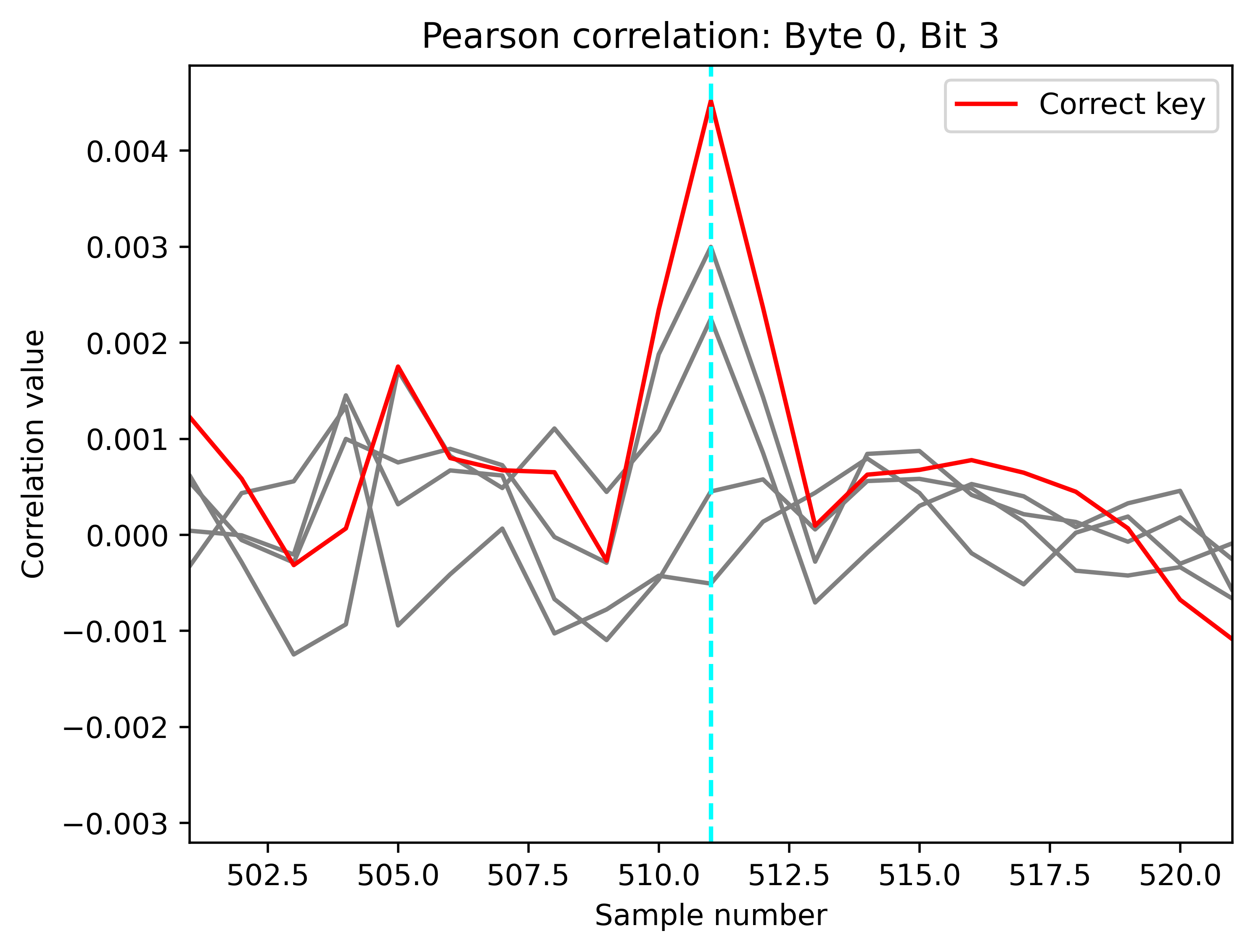}
        \caption{Bit 3}
        \label{fig:cpa_sign:img4}
    \end{subfigure}

    \vspace{0.5em}

    \begin{subfigure}[b]{0.24\textwidth}
        \centering
        \includegraphics[width=\linewidth]{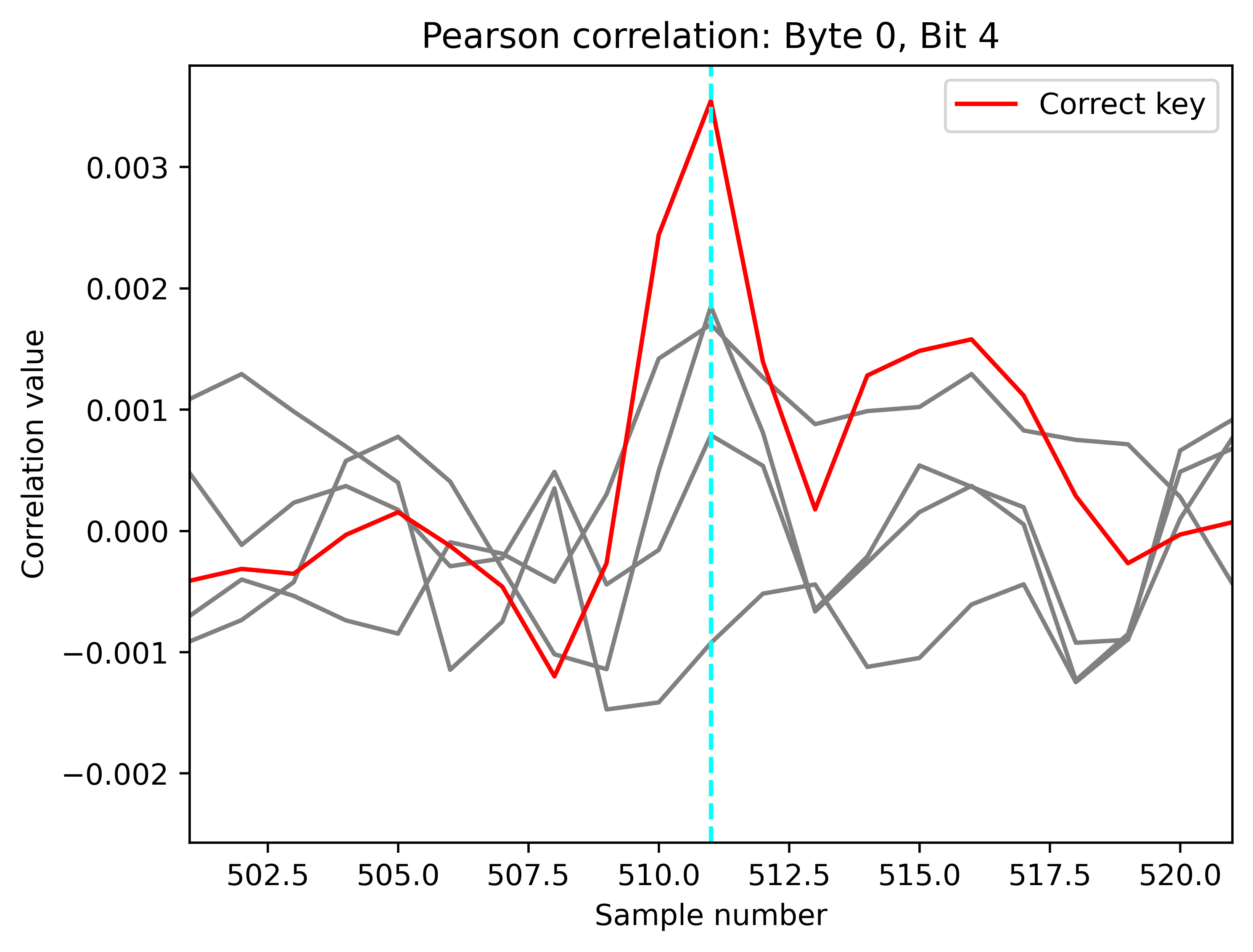}
        \caption{Bit 4}
        \label{fig:cpa_sign:img5}
    \end{subfigure}
    \hfill
    \begin{subfigure}[b]{0.24\textwidth}
        \centering
        \includegraphics[width=\linewidth]{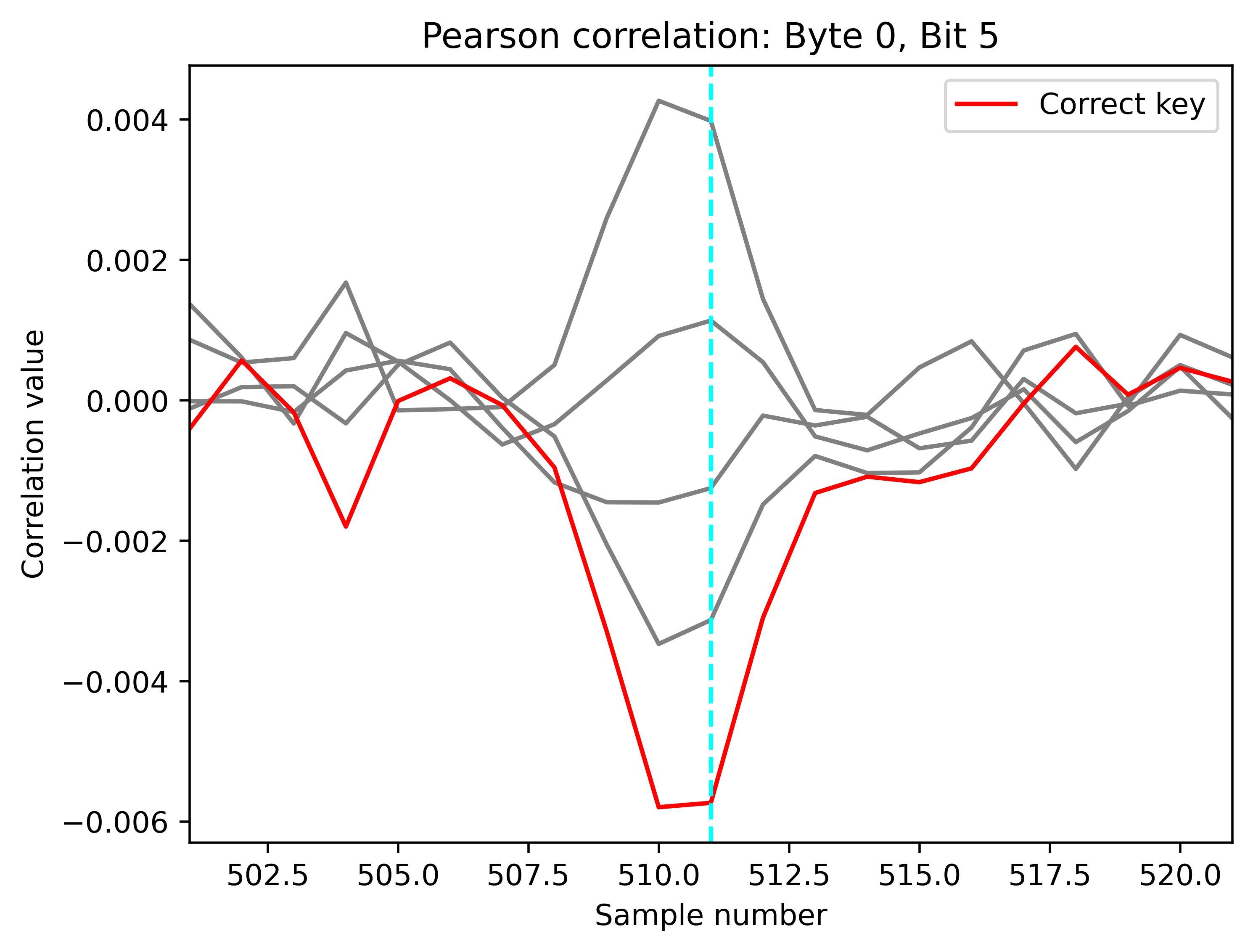}
        \caption{Bit 5}
        \label{fig:cpa_sign:img6}
    \end{subfigure}
    \hfill
    \begin{subfigure}[b]{0.24\textwidth}
        \centering
        \includegraphics[width=\linewidth]{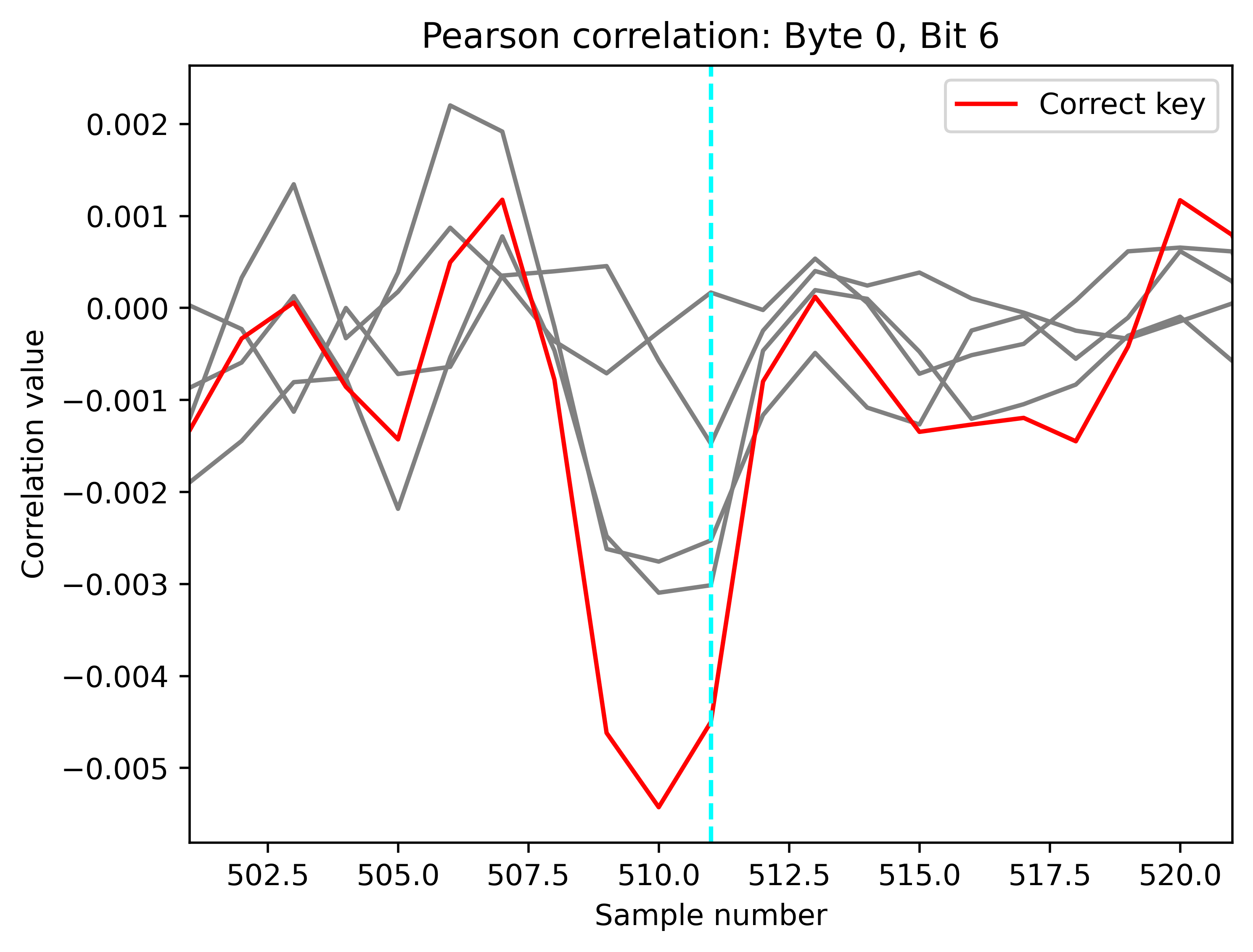}
        \caption{Bit 6}
        \label{fig:cpa_sign:img7}
    \end{subfigure}
    \hfill
    \begin{subfigure}[b]{0.24\textwidth}
        \centering
        \includegraphics[width=\linewidth]{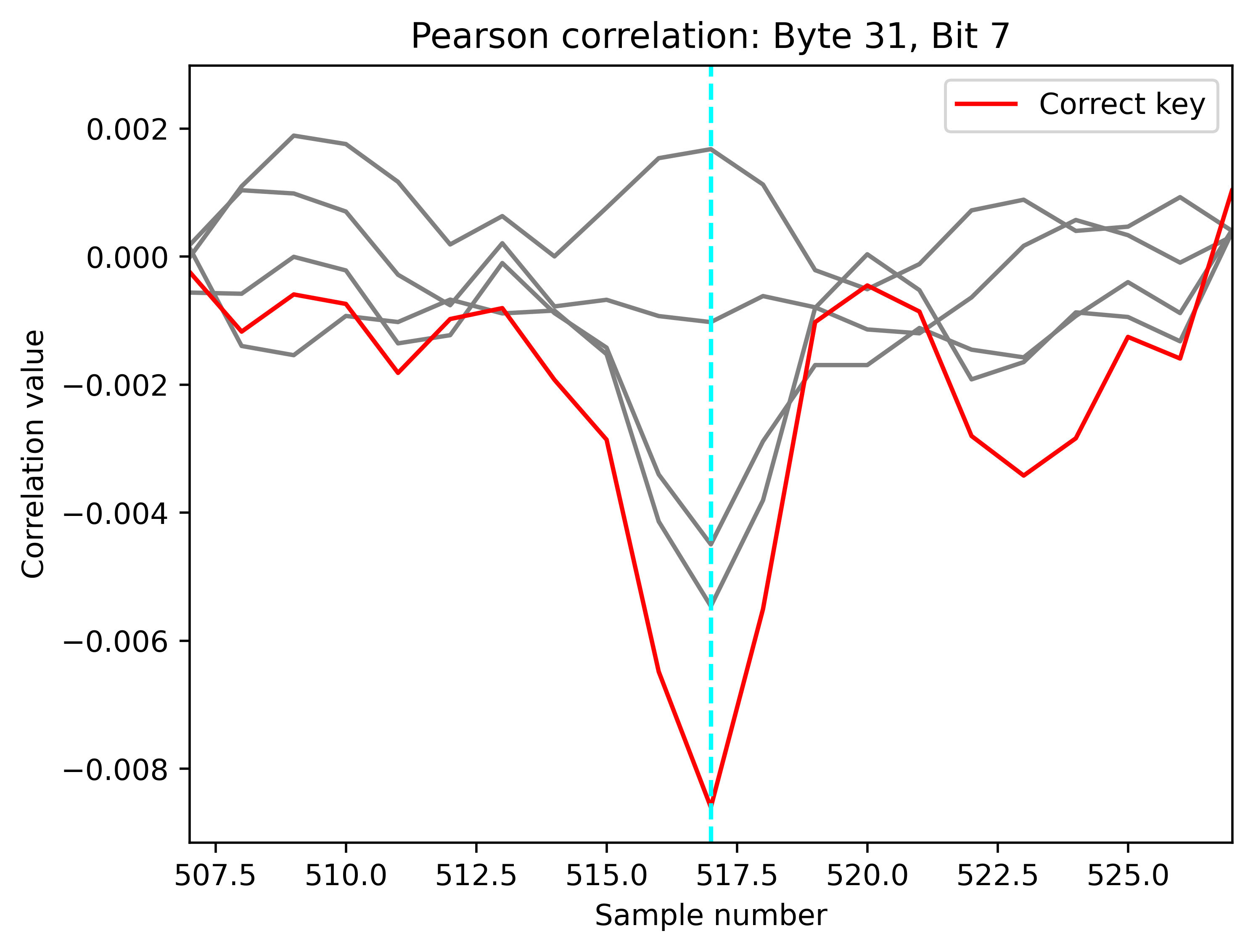}
        \caption{Bit 255}
        \label{fig:cpa_sign:img8}
    \end{subfigure}
    
    \caption{Correlation value of the first bits. In red, the correlation with the correct coefficient guess, in grey the incorrect coefficient guesses. In the dashed blue line the point of interest.}
    \label{fig:cpa_sign}
\end{figure}

We have also verified the prediction that we did in Section~\ref{subsec:root-cause} about the sign of the correlation value. As expected the first 5 bits have a positive correlation sign, while the rest of the bits have negative correlation. In Figure~\ref{fig:cpa_sign} we show the correlation value for the first six bits, as well as the last bit.

\section{Discussion}
\label{sec:discussion}

\subsection{First-Order Assessment Is Necessary but Not Sufficient}

A first-order masked design is not expected to resist second-order attacks, and the
target indeed passes first-order TVLA~\cite{twobirds}, as does our own first-order
analysis (Fig.~\ref{fig:correlation1}). What makes this leak relevant is its cost: both
shares of each message word are written into the state register in the same cycle, so
the attack is univariate and succeeds with relatively few traces. Moreover, it lies not
in the protected non-linear $\chi$ step but in the linear absorption, which
per-component evaluations do not single out. This motivates end-to-end assessments
that include linear operations and test for univariate higher-order leakage.

\subsection{Countermeasures}
\label{subsec:countermeasures}


The leak of Section~\ref{subsec:root-cause} has two enabling properties: both Boolean
shares of a message lane are written into the state register in the same clock cycle,
and the register transition is taken from a \emph{constant} reference
($\texttt{0x1f}$ on the first lane, $0$ on the others). Either property, removed,
disables the attack; we target the reference, as it admits a fix that is local to the
absorb and leaves the Keccak schedule otherwise untouched.

The distinguisher of Section~\ref{sec:attack} exploits that, per message bit, the
same-cycle Hamming distance of the two share registers has a value-dependent variance
\emph{only because the reference is fixed across traces}: a bit whose reference is~$0$
transitions with distance $\{0,2\}$ for a message bit~$0$ and $1$ for a message
bit~$1$. It is therefore enough to randomise the reference of \emph{one} of the two shares, so both its mean and its variance become message-independent. Concretely, a single fresh random word~$r$ masks share~$0$. Instead of writing that share into the state region in one step, it is absorbed in two steps, while share~$1$ is
absorbed directly as before:
\begin{align}
    \text{(i)}\quad & \texttt{reg\_s}^{0}\leftarrow \texttt{reg\_s}^{0}\oplus r,\\
    \text{(ii)}\quad & \texttt{reg\_s}^{0}\leftarrow \texttt{reg\_s}^{0}\oplus\bigl(r\oplus \texttt{msg}^{0}\bigr),\\
    \text{(iii)}\quad& \texttt{reg\_s}^{1}\leftarrow \texttt{reg\_s}^{1}\oplus \texttt{msg}^{1},
\end{align}

where $r$ is drawn fresh and independently for each absorbed message word. Because the state is zero-initialised for the first absorb block, step~(i)
leaves share~$0$ holding $r$ and step~(ii) leaves it holding $\texttt{msg}^{\,0}$, while step~(iii) leaves share~$1$ holding $\texttt{msg}^{\,1}$; the absorbed pair
$(\texttt{msg}^{\,0},\texttt{msg}^{\,1})$ is unchanged and the sponge remains correct.
The leaking write is now step~(ii), a transition from the random reference~$r$ to
$\texttt{msg}^{\,0}$, whose Hamming distance $\mathrm{HW}(r\oplus\texttt{msg}^{\,0})$ is
uniform and decorrelated from the unmasked message bit; share~$1$ still transitions from
a fixed reference, but on its own it carries no information about the message. Only the four message lanes require this treatment; the $H(pk)$ lanes carry public, key-independent data and may be absorbed as
before.

\begin{figure}[h]
    \centering
    \begin{subfigure}[b]{0.44\textwidth}
        \centering
        \includegraphics[width=\linewidth]{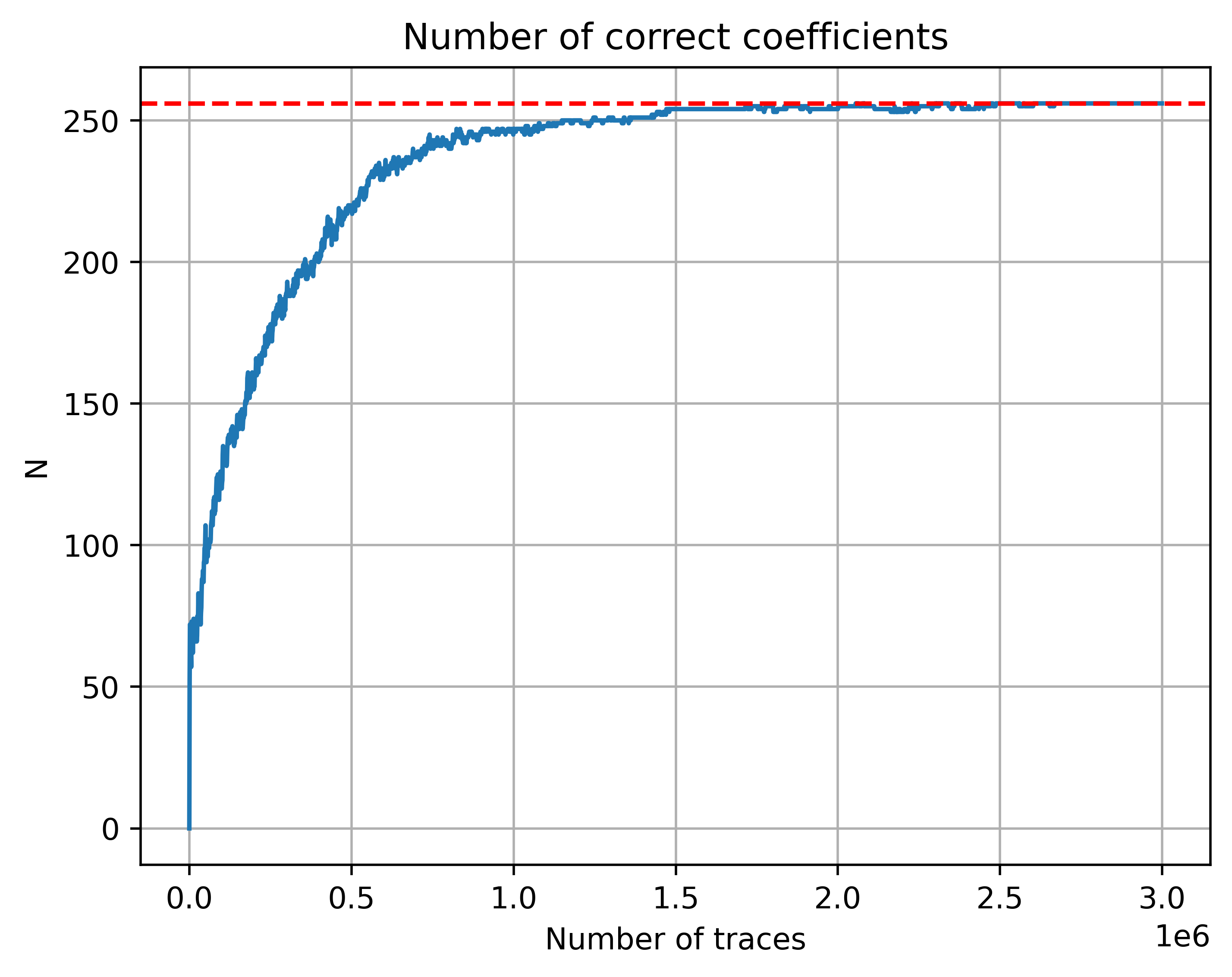}
        \caption{Original implementation.}
        \label{fig:CPA_naive:original}
    \end{subfigure}
    \hfill
    \begin{subfigure}[b]{0.44\textwidth}
        \centering
        \includegraphics[width=\linewidth]{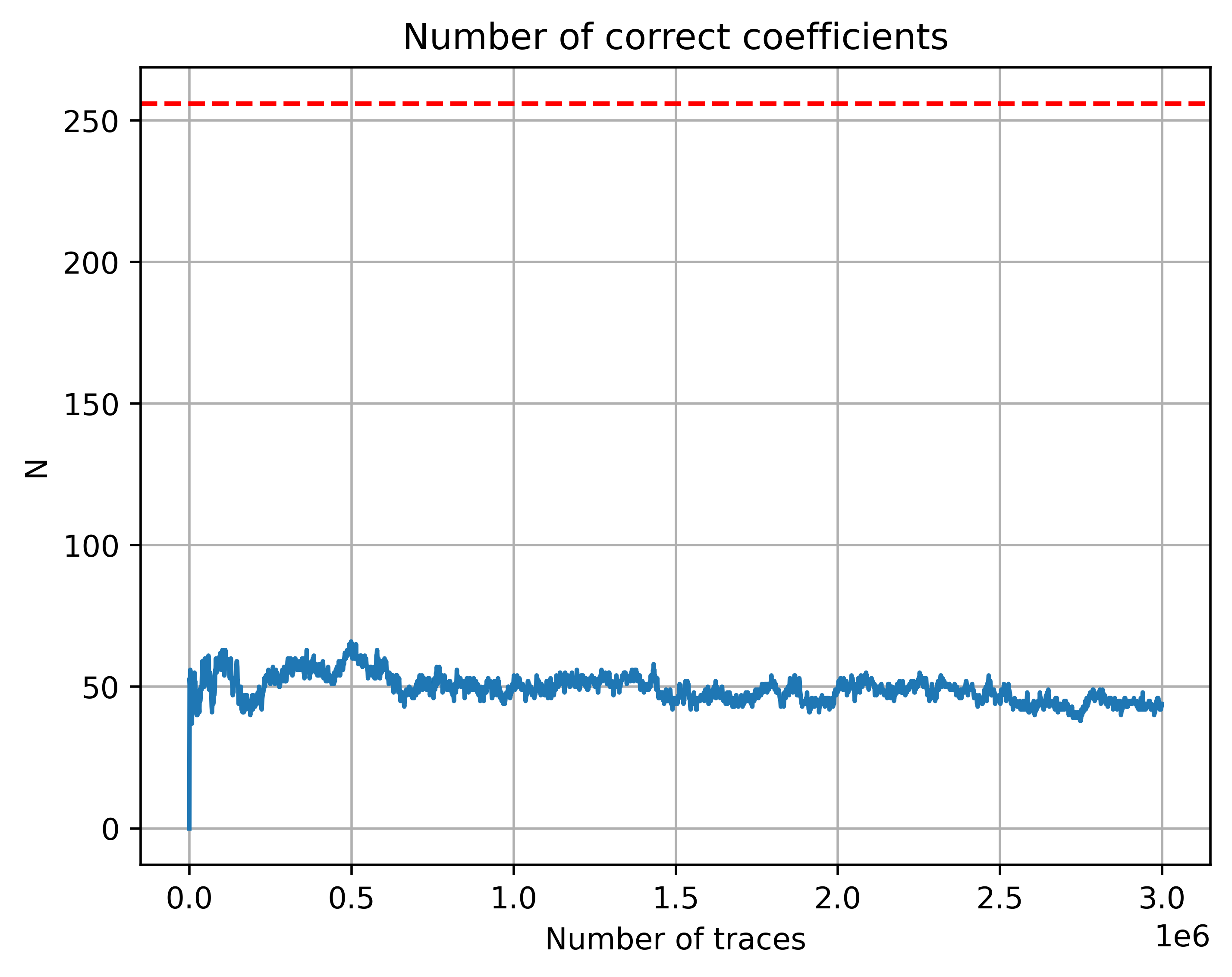}
        \caption{Our countermeasure.}
        \label{fig:CPA_naive:contramedida}
    \end{subfigure}
    
    \caption{Number of coefficients guessed correctly, as a function of the number of used traces.}
    \label{fig:CPA_naive}
\end{figure}

We implemented this countermeasure in the target core and validated it
experimentally. We re-acquired power traces during \mlkem{} decapsulation on the
protected implementation and re-ran the second-order CPA of Section~\ref{sec:attack}. The per-coefficient distinguisher no longer separates the correct hypothesis
from the incorrect ones, and the attack fails to recover the key with 3M traces, confirming that the randomised reference removes the exploitable second-order leakage. In Figure \ref{fig:CPA_naive} we compare the attack performance on the original implementation and on the implementation with countermeasures.

The countermeasure requires $256$ fresh random bits per decapsulation and one additional
pass of the four message lanes through the absorb datapath, which is negligible relative to the Keccak-$f$ permutation that
follows. The randomness can be supplied by the PRNG already instantiated for the masked
gadgets~\cite{twobirds}. The cost of the countermeasure in hardware resources is 1.2K LUTs (+2.6\%) and 195 FFs (+0.7\%). In terms of latency, the countermeasure adds only 2 clock cycles to every ML-KEM operation and to ML-DSA key generation and verification. For ML-DSA signing, the overhead depends on the number of rejection-loop iterations, but remains a few clock cycles per signature. This is markedly cheaper than the alternative of masking the entire
Keccak state to second order, which would double the state and the linear steps and
require a second-order masked $\chi$; the leak is confined to the message absorb, and so is the fix.

Another countermeasure would be frequent secret key refreshing. This attack needs \Ntraces~queries, all using the same long term secret key. If the secret key is refreshed with less than this amount of queries the attacker is not able to acquire enough traces for a successful attack.

\subsection{Limitations}

The attack is trace-hungry: recovering a secret polynomial takes on the order of
\Natt~traces, and the full \mlkem{}-768 key three such sets, acquired
here in a continuous campaign of roughly \Tacquisition~hours. This cost is inherent to a
second-order distinguisher on a first-order masked target, it is the price the
masking is designed to impose. Because the target key
is long-term and static, an adversary may accumulate the required traces incrementally.
A deployment that rate-limits decapsulation, bounds the number of queries under a given
key, or rekeys frequently would correspondingly raise the effort of the trace collection or make it outright impossible.

The adversary must have physical access to the target, the ability to query it with
chosen ciphertexts and to measure its power consumption during decapsulation under a
fixed secret key. These assumptions are standard for chosen-ciphertext side-channel
message recovery and are no stronger than the adversary model under which the target was evaluated~\cite{twobirds}.

The only device-specific quantity the attack needs is the location of the leaking clock
cycles. This is obtained without profiling from the public RTL by simulation
(Section~\ref{subsec:strategy}), so no clone device and no knowledge of the
internal masks is required. Where profiling is useful, to confirm the points of interest
by second-order correlation, it can be performed \emph{online} on the target itself:
honestly generated ciphertexts decapsulate to messages the adversary already knows, which
provides labeled traces even under a fixed, unknown key, again without a clone or
knowledge of the shares. The distinguisher is a non-profiled correlation over the absolute
value, so it builds no per-device template and requires no cross-device model transfer.
For these reasons we expect the attack to port across instances of the same design with
no more than a re-identification of the leaking cycle; we have, however, evaluated a single
CW305 board, and an experimental demonstration of cross-device portability is left as
future work.

The attack targets the \mlkem{} decapsulation path and does not transfer to the \mldsa{}
signing path, even though the two schemes share the same masked Keccak core.
\mldsa{} signing exposes no comparable
chosen-input intermediate: it absorbs no secret-key-dependent message that the attacker
can both control and predict per coefficient, so there is no analogous quantity to
correlate and no CPA target on the shared absorb. Assessing whether the \mldsa{} path
leaks through a different mechanism is an independent question that we do not address, and is left as
future work.

\section{Conclusion and Future Work}
\label{sec:conclusion}

We presented a side-channel evaluation of the first-order masked, unified
\mldsa{}/\mlkem{} FPGA architecture of Dobias et al.~\cite{twobirds}. We do not find any exploitable first order leakage on our evaluation. Extending the analysis to higher order, we do find a second order leakage, and we mount an attack to exploit it. To our knowledge
this is the first key-recovery attack on this architecture, and the first second-order
side-channel attack on a public masked PQC hardware KEM. The
leakage lies in the Fujisaki--Okamoto re-encryption, which absorbs the decrypted message
into a two-share Keccak state by writing both Boolean shares of each message lane into the
same register in a single clock cycle; this exposes the Hamming weight of the unmasked
message in the variance of the leakage, i.e.\ at second order. A chosen-ciphertext
second-order CPA that forces this leakage to depend on one secret coefficient at a time
recovers the full \mlkem{}-768 secret key from \Ntraces~traces. The root cause is
corroborated by the correlation-sign structure we predicted a priori and confirmed
experimentally (Sections~\ref{subsec:root-cause},~\ref{subsec:results}).

The finding is instructive beyond the specific target. The masked Keccak devotes its
protection to the single non-linear step, $\chi$, evaluating it with register stages that keep the shares separated; yet the second-order leak lies in the plain linear absorption of the message, where the parallel datapath updates both shares of a state lane in the same clock cycle. The core is first-order secure and passes the designers' first-order TVLA, but it is not second-order secure, and a first-order test, which inspects only the mean of the leakage, cannot reveal a dependency carried in its variance. For masked
lattice-KEM hardware this reinforces that first-order, per-component leakage assessment is necessary but not sufficient, and it motivates end-to-end second-order evaluation and, ultimately, formal probing-security verification of the datapath under a glitch-extended model~\cite{isw2003}. The flaw itself is inexpensive to close: randomising the pre-absorption state of the Keccak register per execution is designed to remove the second-order dependency (Section~\ref{subsec:countermeasures}).

Several questions remain open. An experimental demonstration of portability across
devices would complement our single-board evaluation, although the attack requires no
per-device template. Whether the \mldsa{} signing path, which shares the same masked
Keccak, leaks through a different mechanism is an independent question, as the
chosen-ciphertext message-recovery structure that our attack relies on has no direct
signing analogue. It is also natural to ask whether other masked components of unified
PQC cores exhibit similar same-cycle second-order leaks. More broadly, our results motivate the routine
application of higher-order leakage assessment and formal verification to masked
post-quantum hardware before such designs are reused as trusted building blocks.

\subsubsection*{Acknowledgements.}
This work has been funded by the European Union under Grant Agreement No.~101225691 QARC, which is supported by the European Cybersecurity Competence Centre.
The funders had no role in the study or the preparation of the manuscript.

\subsubsection*{Data availability.}
The source code of the countermeasure, and the power traces datasets are available at \url{\zenodolink}

\bibliographystyle{splncs04}
\bibliography{refs}

\end{document}